\documentclass[11pt,a4paper]{article}
\usepackage[margin=25mm]{geometry}
\usepackage[T1]{fontenc}
\usepackage{times}
\usepackage{microtype}
\usepackage{amsmath,amssymb}
\usepackage{graphicx}
\usepackage{booktabs,tabularx,longtable,array}
\usepackage{ragged2e}
\usepackage{enumitem}
\usepackage{flafter}
\usepackage{placeins}
\usepackage[numbers,sort&compress]{natbib}
\usepackage{xurl}
\usepackage{hyperref}
\hypersetup{hidelinks,hypertexnames=false,
pdftitle={Retrieval Usefulness as an Automatic Preference Signal for Small RAG Models},
pdfauthor={Yuxu Ge}}
\setlist{nosep,leftmargin=1.6em,topsep=0.3em}
\newcolumntype{Y}{>{\raggedright\arraybackslash}X}
\newcolumntype{C}{>{\centering\arraybackslash}X}
\newcolumntype{R}{>{\raggedleft\arraybackslash}X}
\numberwithin{figure}{section}
\numberwithin{table}{section}
\title{Retrieval Usefulness as an Automatic Preference Signal for Small RAG Models}
\author{Yuxu Ge\\
\href{mailto:research@yuxu.ge}{\texttt{research@yuxu.ge}}\\
\small ORCID: \href{https://orcid.org/0009-0008-2990-4886}{0009-0008-2990-4886}}
\date{}
\begin{document}
\maketitle
\begin{abstract}
Can retrieval usefulness provide an automatic preference signal for small retrieval-augmented generation (RAG) models without human preference annotation? We generate synthetic questions and references from unlabelled passages, compare answers generated with and without retrieval, and use post-hoc exact-match and token-F1 scores to construct Direct Preference Optimization (DPO) pairs. Neither candidate sees the synthetic reference during generation. The final mixed-source pool contains 111,096 deduplicated pairs from SQuAD, TriviaQA and HotpotQA evidence. On a fixed 2,000-question SQuAD evaluation, DPO increases RAG F1 from 0.2347 to 0.3359 for Qwen2.5-1.5B and from 0.1535 to 0.2578 for Llama-3.2-1B. Randomising preference directions removes the lexical gain. However, the automated semantic-correctness difference is only +0.60 percentage points, with a 95\% interval of [$-0.79$, +2.04]; an origin-blinded author comparison also finds no detectable semantic advantage. A semantic audit finds reversed directions in about 60\% of decidable retrieval-hurts cases in the audit samples. Correcting 375 high-confidence errors yields no detectable downstream benefit, while controlled direction-noise experiments show F1 degradation from 10\% corruption and collapse under full inversion. These results establish lexical and short-answer format alignment across two small-model families, but do not establish the outcome signal as a sufficient proxy for semantic correctness or faithful evidence use.
\end{abstract}
\tableofcontents
\clearpage
\section*{Overview}

\paragraph{Problem and motivation.}
Small language models can answer questions with the help of retrieved
documents, but creating human preference labels for their answers is slow and
expensive. This paper asks whether the observed benefit of retrieval can
provide a low-cost training signal. The aim is not to build a new retriever,
but to test whether a generator can learn from automatically constructed
comparisons while the retrieval system remains fixed.

\paragraph{Approach.}
The system reads an otherwise unlabelled passage and creates a question and a
short synthetic reference answer. It then answers the question twice: once
with retrieved passages and once without them. Neither candidate sees the
reference. Only afterwards are both answers compared with it. The
better-matching answer becomes the preferred response for Direct Preference
Optimization (DPO), a method that trains the model to favour one response over
another. For example, one question asks for a university's main seminary. A
retrieved passage reads: ``Its main seminary, Moreau Seminary, is located on
the campus across St.\ Joseph lake from the Main Building.'' The
retrieval-conditioned answer, ``Moreau Seminary'', matches the synthetic
reference, while the answer without retrieval incorrectly says ``St.\
John's Seminary''. The resulting pair teaches a preference for the former;
the reference itself is never used as a response target.

The main experiment builds about 111,000 such comparisons from SQuAD,
TriviaQA and HotpotQA evidence passages, without using their human answers to
decide the preference direction. Two small open-weight model families are
trained under the same mixed-source setup. A separate, supporting SQuAD-only
study supplies supervised baselines, quantity and context controls, and
cross-domain checks. These stages use different data and evaluation sets, so
their absolute scores are not treated as directly comparable.

\paragraph{Headline findings.}
On the fixed 2,000-question main evaluation, training improves token-overlap
F1 by about ten percentage points for both model families. Randomising the
preference directions removes this gain, showing that the direction carries
useful information. However, better overlap scores do not demonstrate better
factual reasoning. An independent automated comparison estimates only a 0.6
percentage-point semantic-correctness advantage, with uncertainty spanning no
difference. A small origin-blinded author comparison also finds no detectable
semantic advantage. The clearest observed change is stylistic: trained answers
become shorter and more similar in form to short references.

\paragraph{Reliability and implications.}
The audit finds a systematic weakness in cases automatically labelled as
``retrieval hurts'': roughly 60\% of the decidable cases in the audit samples
point in the wrong semantic direction. Correcting the high-confidence subset
does not produce a detectable downstream benefit in this setup. Controlled
noise tests nevertheless show that direction errors matter: token-overlap
performance declines when 10\% of the training labels are deliberately
corrupted, and collapses when every preference is inverted. A separate language-model judge instead prefers
longer, more detailed answers. The main conclusion
is therefore deliberately narrow. Retrieval-outcome comparisons are useful
for lexical and short-answer format alignment, but they are not established
as a stand-alone signal for semantic correctness or faithful evidence use.

\paragraph{Legal, social, ethical, professional and commercial issues.}
The project uses public research datasets and open-weight models; reuse and
deployment remain subject to their licences. It collects no participant or
private user data. Socially and ethically, noisy labels and style-sensitive
automatic judges could create misleading confidence if overlap gains were
presented as factual improvement. Professionally, the paper therefore keeps
data lineage, uncertainty and negative results visible and does not treat a
machine judge as human ground truth. Commercial use would require independent
human evaluation, licence review, safety and security testing, and monitoring
for domain-specific harms before any deployment.

\medskip
\noindent\begin{minipage}{\textwidth}
\centering
\includegraphics[height=4.4cm]{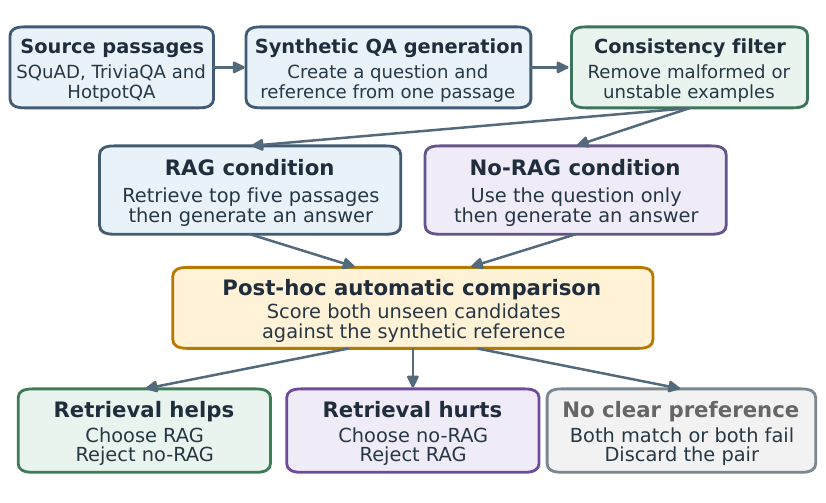}\par
\vspace{2pt}
{\footnotesize The automatic preference-construction pipeline: both answers
are generated without access to the synthetic reference, which is used only
afterwards to choose the preferred answer or discard the pair.\par}
\end{minipage}

\FloatBarrier
\section{Introduction}
\label{chap:introduction}

Retrieval-Augmented Generation (RAG) combines a language model with an
external retrieval system so that answers can be conditioned on documents
selected for the current question \citep{lewis2020rag,guu2020realm}. This is
particularly attractive for small language models: their parametric memory is
limited, but they may still answer accurately when relevant evidence is
available. However, retrieval alone does not guarantee a better answer. The
retriever may return irrelevant or misleading passages, and the generator may
fail to identify or correctly use the evidence even when it is present.

This project studies whether the observed usefulness of retrieval can itself
provide a low-cost training signal. The base model first reads an otherwise
unlabelled passage and generates a question and a short \emph{synthetic
reference answer}. For the same question, it then produces one answer with
retrieved passages and one without them. The synthetic reference is used only
as an automatic scoring aid: it is not a human gold answer and it is not copied
into the final training record. Exact Match (EM) checks whether normalised
answers are identical, while token-level F1 measures word overlap.

If the retrieval-conditioned answer scores better, it becomes the
\emph{chosen} response and the no-retrieval answer becomes the
\emph{rejected} response; the order is reversed when the no-retrieval answer
scores better. A chosen/rejected comparison under the same prompt is called a
\emph{preference pair}. Direct Preference Optimization (DPO)
\citep{rafailov2023dpo} fine-tunes the language model so that chosen responses
become more probable relative to rejected responses. Low-Rank Adaptation
(LoRA) \citep{hu2022lora} performs this fine-tuning by updating a small set of
additional parameters rather than the entire model. Duplicate normalised
questions are removed and all records for the same normalised question are
kept on one side of the train/validation split; this is what
\emph{deduplicated, question-group splitting} means in the rest of the paper.

\subsection{Research Question}

The main research question is:

\begin{quote}
Can retrieval usefulness, estimated post hoc from RAG/no-RAG outcomes against
self-generated references, serve as an automatic preference signal for
fine-tuning small RAG generators without human preference annotation?
\end{quote}

The question is deliberately narrower than proposing a new RAG architecture,
introducing preference optimisation to RAG for the first time, or solving
open-domain retrieval. The retriever is fixed throughout training. The project
therefore asks whether a deliberately weak and inexpensive outcome proxy
improves generator behaviour when retrieved context is present, rather than
whether it produces a better retriever. ``Without human preference
annotation'' describes the supervision setting; it is not itself a claim of
methodological priority over all earlier automatically constructed RAG
preferences.

Four sub-questions make the main question empirically testable:

\begin{enumerate}[label=RQ\arabic*.,leftmargin=3.2em]
  \item Does DPO trained on automatic retrieval-outcome preferences improve
  downstream RAG EM/F1 over the corresponding base model?
  \item Are the mined preferences reliable enough to survive held-out
  question-group validation, semantic audit and controlled noise tests?
  \item How do preference quantity, source mixture and signal quality affect
  performance?
  \item Does the signal transfer across model families, and how dependent is
  the result on retrieval success and corpus fit?
\end{enumerate}

The minimum viable contribution is not conditional on one headline model
score. Even if scaling or transfer is mixed, a reproducible analysis of signal
reliability, harmful retrieval, metric noise and failure cases still answers
an important methodological question about low-cost preference supervision.

\subsection{Scope of the Investigation}

The study evaluates the first self-training cycle: construct preferences from
the base model, fine-tune once, and then audit the resulting signal and policy.
It does not claim a completed multi-round loop in which the trained model
  re-synthesises data for further rounds. Establishing the validity of the first
cycle is a prerequisite for recursion: repeatedly training on a misaligned
proxy could amplify reference-matching behaviour without improving semantic
correctness. The semantic audit in Section~\ref{chap:audit} shows that this
risk is material, particularly for retrieval-hurts labels, and therefore makes
first-cycle reliability the appropriate boundary of the completed study.

\subsection{Motivation}

Preference data are often obtained from human comparisons, gold QA answers,
teacher-model judgements or reference-conditioned target generation. Prior
RAG studies have also constructed preferences automatically, so the present
motivation is not that automatic RAG alignment is unprecedented. The narrower
question is whether a cheaper rule is sufficient: generate both candidates
without showing either one the reference, then infer the preference direction
only afterwards from their outcome difference. Retrieval provides a naturally
paired intervention because the question is held fixed while the availability
of retrieved evidence changes. Although the resulting EM/F1-derived labels
are noisy, they can be generated at scale from passages whose existing QA
labels are ignored, and audited using explicit thresholds, stable pair
identifiers and held-out preference validation.

\subsection{Contributions}

The experiments support six contributions:

\begin{enumerate}
  \item A mixed-source pipeline that turns 583,000 evidence passages from
  TriviaQA, HotpotQA and SQuAD, together with an earlier mixed pool, into
  111,096 deduplicated preference pairs while ignoring the sources' existing
  human QA labels. Both RAG and no-RAG candidates are generated without access
  to the synthetic reference; it is used only afterwards to infer the
  preference direction.

  \item A question-group split that assigns 99,986 pairs to training and
  11,110 to preference validation, with zero overlap after query
  normalisation. A later provenance audit identifies passage-level crossing in
  this historical split and constructs a leakage-safe grouped split for the
  semantic-audit stage.

  \item A cross-family experiment in which Qwen2.5 1.5B and Llama 3.2 1B use
  the exact same preference split. On the frozen 2,000-question evaluation,
  RAG F1 rises from 0.2347 to 0.3359 for Qwen and from 0.1535 to 0.2578 for
  Llama; paired gold-context-cluster bootstrap intervals exclude zero for both
  changes.

  \item A reproducible training pipeline with model-specific chat templates,
  document-aware prompt truncation, checkpoint selection and controls for
  label direction and training-context content. The evaluation separately
  reports evidence retrieved before truncation and evidence actually visible
  to the generator.

  \item A construct-validity and semantic audit of the EM/F1-derived preference labels
  (Section~\ref{chap:audit}). Model-assisted measurements, held-out data and
  qualified human checks converge on the finding that roughly 60\% of
  \emph{decidable retrieval-hurts} cases in the expanded-pool audit samples
  are semantically reversed, while decidable retrieval-helps directions are
  97.8--99.1\% sound. The audit reports the conditional denominator and the
  anchoring, selection and single-rater limitations of the human checks.

  \item A controlled repair ablation and a label-noise dose--response study
  showing that correcting the verified direction errors (3.75\% of pairs)
  produces no detectable downstream evaluation difference, including in a
  fresh comparison with 30--40$\times$ more decidable hurts cases, and that
  sensitivity to direction noise is dose-dependent: surface degradation is
  measurable from a 10\% random-flip dose and full label inversion is
  catastrophic.
\end{enumerate}

Supporting SQuAD-only experiments also provide supervised fine-tuning baselines,
pair-count sweeps, retrieval-stratified analysis and a no-context DPO
ablation. These are retained as supporting evidence but are reported separately
throughout the paper because their optimised recipe is not directly
comparable with the mixed-data run.

\subsection{Paper Structure}

Two historical phase labels occur in the experiment artefacts. In this paper,
\emph{Phase~1} means mixed-source preference construction and its one-cycle
training runs. \emph{Phase~2} means the later canonicalisation, semantic audit,
repair and noise-robustness work. The optimised SQuAD-only experiments are a
separate supporting study, not Phase~2. Descriptive stage names are used where
possible to keep these roles clear.

Section~\ref{chap:literature} reviews RAG training, synthetic supervision and
preference optimisation. Section~\ref{chap:background} provides the technical
background needed for the study. It defines
Transformers, the model families, dense retrieval, LoRA, DPO, the datasets and
the evaluation metrics. Section~\ref{chap:methodology} describes the mixed-data
pipeline and reproducibility controls. Section~\ref{chap:results} reports the
mixed-data results and supporting SQuAD-only ablations as distinct experimental
stages. Section~\ref{chap:audit} reports the semantic label audit, the
repair ablation and the noise dose--response study, which together answer the
label-reliability part of RQ2. Sections~\ref{chap:discussion} and
\ref{chap:conclusion} interpret the findings and state the qualified answer to
the research question.

\FloatBarrier
\section{Literature Review}
\label{chap:literature}

\subsection{RAG Foundations}

REALM integrated a latent retrieval step into language-model pre-training
\citep{guu2020realm}, while RAG combined a dense retriever with a sequence-to-
sequence generator for knowledge-intensive tasks \citep{lewis2020rag}. Dense
Passage Retrieval showed the effectiveness of learned dense representations
for open-domain question answering \citep{karpukhin2020dpr}. Later systems
developed stronger ways to combine and evaluate evidence. Fusion-in-Decoder
encodes multiple retrieved passages independently before decoder-side fusion
\citep{izacard2021fid}; REPLUG adapts retrieval around a frozen black-box
language model \citep{shi2024replug}; and ChatQA shows that context-aware QA
behaviour benefits from explicit second-stage training \citep{liu2024chatqa}.

These systems establish that retrieval quality and generator behaviour are
separate bottlenecks. The present project fixes the retriever and focuses on
the second problem: whether a small generator can learn to use a fixed set of
retrieved documents more effectively.

\subsection{Training Models to Use Retrieved Evidence}

RAFT trains models to distinguish useful evidence from distractor documents
\citep{zhang2024raft}. RA-DIT uses instruction tuning for both retriever and
generator \citep{lin2024radit}, while SimRAG uses synthetic QA and consistency
filtering for domain adaptation \citep{rang2025simrag}. Self-RAG adds explicit
reflection tokens for retrieval, relevance and support decisions
\citep{asai2024selfrag}. CRAG uses a retrieval evaluator to trigger corrective
actions \citep{yan2024crag}, and FLARE retrieves dynamically when generation
confidence becomes low \citep{jiang2023flare}.

RAG-Studio is a particularly close self-alignment system
\citep{mao2024ragstudio}. It starts from a domain corpus, generates synthetic
questions and answers, retrieves additional passages, and constructs preferred
and non-preferred generator responses without human-labelled in-domain data.
Its preferred response is nevertheless generated with access to the synthetic
answer and grounding passage, and it uses ORPO while jointly adapting a 7B--8B
generator and retriever. SD-RA-IT also samples responses both with and without
retrieval and evaluates a DPO variant \citep{finlayson2025selfdemos}, but it
retains ground-truth supervision from human-written instruction responses and
uses substantially larger judge and generator models.

These studies show that neither synthetic QA nor automatically constructed RAG
preferences are individually new. This project uses a narrower construction:
the retriever is fixed, both candidate answers are generated without seeing
the reference, and only their post-hoc outcome difference determines the
chosen/rejected direction under a shared retrieval-conditioned training prompt.

\subsection{Synthetic Supervision and Self-Training}

Self-Instruct demonstrated that language-model-generated instructions can be
used for self-improvement when generation is paired with filtering
\citep{wang2023selfinstruct}. SPIN uses iterative self-play fine-tuning
\citep{chen2024spin}, while self-rewarding models use model-generated judgements
for preference training \citep{yuan2024selfrewarding}. These methods motivate
low-cost supervision but also expose the risk of recursive training on noisy
model outputs. Model collapse remains a known concern when synthetic data is
used without sufficient quality control \citep{shumailov2024collapse}.

The present pipeline reduces, but does not eliminate, this risk. Synthetic QA
is filtered through round-trip consistency; preference pairs require a clear
RAG/no-RAG outcome difference; pairs receive stable identifiers; and the final
split is performed by normalised question. The labels still depend on
synthetic answers and token-overlap metrics, so manual audit and control
experiments remain necessary.

\subsection{Preference Optimisation for RAG}

DPO directly optimises a policy from chosen and rejected responses without an
explicit reward model \citep{rafailov2023dpo}. The closest preference-direction
mechanism is RPO \citep{shi2025rpo}: it generates answers with and without
retrieval, compares both against gold answers, and retains cases in which
retrieval helps or hurts. RPO then combines supervised fine-tuning with a
retrieval-aware objective on 7B--8B models. Self-Selection-RGP similarly
constructs internal-knowledge and retrieval-conditioned answers, using
GPT-3.5 and gold QA labels to filter pairs before DPO training on 7B and 13B
models \citep{weng2025selfselection}.

Work at the same scale as the present study also exists. RoseRAG evaluates
Qwen2.5-1.5B and Llama-3.2-1B, but places the ground-truth answer in the prompt
used to generate preferred rationales and filters them by rejection sampling
\citep{liu2025roserag}. The contemporaneous RIMS study extends this design with
multi-pair smoothing and multiple preference objectives; it likewise supplies
the gold answer when generating and filtering preferred responses
\citep{tian2026rims}. These methods establish that small-model RAG preference
optimisation is feasible, but not whether a reference-hidden, post-hoc
RAG/no-RAG outcome comparison is a valid proxy.

Two further strands are conceptually adjacent. GainRAG defines passage gain
using contrastive perplexity and trains a middleware selector rather than the
generator \citep{jiang2025gainrag}. Probing-RAG generates with and without
retrieval, labels correctness against ground truth, and trains hidden-state
probers to decide whether retrieval is needed \citep{baek2025probingrag}.
RAG-DDR instead uses differentiable data rewards for broader system-level
optimisation \citep{li2025ragddr}, while DPO-ST shows that self-generated
preferences can support iterative reasoning outside RAG
\citep{wang2024dpost}.

Compared with these methods, this project does not claim to introduce
preference optimisation to RAG. It tests whether an intentionally inexpensive
answer-level proxy is sufficient for fixed-retriever 1B--1.5B generators and
whether the proxy's inferred directions remain defensible under semantic
audit.

\subsection{Label Noise in Preference Learning}

Because the project's preference directions are derived from noisy automatic
metrics, the classical literature on learning under label noise is directly
relevant. Statistical learning theory shows that many losses can be corrected
or remain consistent under class-conditional label noise
\citep{natarajan2013noisy}, and surveys of label-noise robustness document
that small fractions of mislabelled data are often absorbed by averaging
effects during training \citep{frenay2014survey}. For preference optimisation
specifically, \citet{chowdhury2024provably} analyse DPO under noisy preference
flips, prove that vanilla DPO degrades as the flip rate grows, and propose a
noise-robust variant; their theoretical setting --- random direction flips at
a known rate --- corresponds closely to the dose--response experiment in
Section~\ref{chap:audit}. This project contributes an empirical counterpart
in a real (rather than simulated) pipeline: the noise is produced by an
actual metric failure, its rate and location are measured by a multi-source
audit, and the damage curve is traced from the observed 3.75\% intervention
dose to full inversion.

\subsection{Research Gap}

Prior work covers every broad ingredient of this project: synthetic RAG
self-training, automatic preference construction, RAG/no-RAG comparisons and
small-model preference optimisation. The remaining gap is therefore not
``RAG training without human preferences''. Existing systems either use human
gold answers or large-model judgements to determine correctness
\citep{shi2025rpo,finlayson2025selfdemos,weng2025selfselection}, or generate
the preferred response with explicit access to a gold or synthetic target
\citep{mao2024ragstudio,liu2025roserag,tian2026rims}.

It remains unclear whether two naturally generated candidate answers can be
ordered only after generation, using a short self-generated reference and a
binary EM/F1 threshold-crossing rule, and still provide a useful signal for fixed-retriever
1B--1.5B generators. Equally importantly, the nearby literature gives limited
evidence about the construct validity of such mined directions: how often a
lexical preference reverses under semantic judgement, where those failures
concentrate, and whether repairing or injecting errors measurably changes the
trained policy. This project addresses that narrower empirical gap across two
model families.

\subsection{Critical Synthesis}

The closest methods share substantial components with this project. Table~\ref{tab:critical-synthesis}
therefore identifies both the overlap and the residual distinction rather than
treating prior work as a list of interchangeable baselines.

This comparison exposes the project's main trade-off. The proposed label rule
is cheaper than systems requiring gold QA labels, large-model judges or
reference-conditioned target generation, but the lower supervision cost is
purchased with noisier labels and a narrower claim. The empirical burden is
therefore not to outperform every RAG architecture; it is to show that the
automatic signal changes the base model, survives meaningful controls and
transfers beyond one model family while clearly reporting what the metric does
and does not establish.

The resulting gap is narrower than ``training RAG without labels'' in general.
The project asks whether a reference-hidden, post-hoc comparison is useful at
small scale and whether gains measured by its labelling metric survive
independent reliability checks. It therefore evaluates both optimisation
success and construct validity: learning the mined ordering does not by itself
establish better semantic answers.

\begin{table}[p]
\centering
\caption{Critical comparison of closely related training approaches.}
\label{tab:critical-synthesis}
\small
\begin{tabularx}{\textwidth}{@{}>{\raggedright\arraybackslash}p{0.15\textwidth}>{\raggedright\arraybackslash}p{0.25\textwidth}Y Y@{}}
\toprule
\textbf{Method} & \textbf{Pair or signal construction} &
\textbf{Supervision and scale} & \textbf{Residual distinction} \\
\midrule
RAG-Studio \citep{mao2024ragstudio} & Synthetic QA; corrected rationale/answer
preferred to failed RAG output. & No human in-domain labels; ORPO; 7B--8B;
joint generator--retriever tuning. & Preferred output is generated with the
synthetic target and grounding passage, not mined from a natural RAG/no-RAG
outcome pair. \\
RPO \citep{shi2025rpo} & Retains cases where retrieval changes correctness in
either direction. & Human gold QA and answer-bearing pages; SFT plus custom
RPO; 7B--8B. & Closest direction rule, but with stronger supervision and a
retrieval-aware objective. \\
SD-RA-IT \citep{finlayson2025selfdemos} & Samples with/without-retrieval
candidates and applies SFT or DPO to selected demonstrations. & Human-written
gold responses and large judges; 8B/70B. & Selects an in-distribution
demonstration rather than testing a synthetic-reference outcome margin. \\
Self-Selection-RGP \citep{weng2025selfselection} & Internal and RAG answers
form DPO data for answer selection. & GPT-3.5 generation/judging, gold QA;
7B/13B. & Optimises explicit selection between two presented answers rather
than one retrieval-conditioned generator. \\
RoseRAG / RIMS \citep{liu2025roserag,tian2026rims} & Reference-conditioned
rationales preferred to vanilla RAG outputs. & Gold answers; target SLM
generation; includes 1B--2B models. & Establishes small-model preference
training, but the preferred response sees the target before generation. \\
This study & Natural RAG and no-RAG outputs are ordered post hoc by a synthetic
reference match rule. & Existing QA labels ignored; fixed retriever; DPO;
1B--1.5B. & Tests feasibility and label reliability rather than claiming the
broad ingredients as new. \\
\bottomrule
\end{tabularx}
\end{table}

\FloatBarrier
\section{Background}
\label{chap:background}

This section defines the technical concepts needed to understand the method.
It is intentionally separated from the literature review: the previous
section compares related research, whereas this section explains the models,
training objectives, datasets and metrics used in the experiments.

\subsection{Transformer Language Models}

Modern language models are built on the Transformer architecture
\citep{vaswani2017attention}. Self-attention allows each token representation
to combine information from other positions in the sequence. Decoder-only
language models are normally trained to predict the next token given previous
tokens. Instruction tuning then adapts this general language-model objective
to natural-language commands and conversational formats.

In this project, the generator operates in two input conditions. In the
no-RAG condition, it receives only an instruction and question and must rely on
parametric memory. In the RAG condition, the prompt also contains retrieved
passages. The same underlying model therefore provides a paired comparison of
answer quality with and without external evidence.

\subsection{Qwen2.5 and Llama 3.2}

Qwen2.5-1.5B-Instruct is the primary generator used for pipeline development
\citep{qwen2024qwen25}. Its small size makes repeated LoRA and DPO experiments
feasible under limited memory while preserving modern instruction-following
behaviour. Llama 3.2 1B is used as a second model family
\citep{dubey2024llama3}. It receives the exact same preference split as Qwen,
which tests whether the signal depends on one tokeniser, prompt style or model
family.

Model-specific chat templates are applied during DPO training. This matters
because instruct models are trained with different control tokens and message
formats. Omitting the expected template can change the effective input
distribution and make a comparison between model families unreliable.

\subsection{Retrieval-Augmented Generation}

RAG combines parametric memory with an external corpus
\citep{lewis2020rag}. Given a question $q$, a retriever selects passages
$d_1,\ldots,d_k$. The generator then models
\begin{equation}
  p(y \mid q, d_1,\ldots,d_k),
\end{equation}
where $y$ is the generated answer. Retrieval may help when the selected
passages contain relevant evidence, but it can hurt when passages are
irrelevant, misleading or poorly interpreted.

The experiments use the exact encoder
\path{sentence-transformers/all-MiniLM-L6-v2}, which maps questions and
passages to 384-dimensional sentence embeddings \citep{reimers2019sentencebert}.
Both document and query vectors are $L_2$-normalised. A FAISS
\texttt{IndexFlatIP} index performs exact inner-product search
\citep{johnson2019faiss}; on normalised vectors this ranking is cosine
similarity. Each question retrieves the top five passages. The encoder, index
type and corpus are frozen within every comparison, so a model difference
cannot be attributed to retriever training.

\subsection{LoRA}

Low-Rank Adaptation (LoRA) is a parameter-efficient fine-tuning method
\citep{hu2022lora}. For a frozen weight matrix $W_0$, LoRA represents the
trainable update as
\begin{equation}
  W = W_0 + BA,
\end{equation}
where $A$ and $B$ have rank much smaller than the original matrix dimensions.
Only the low-rank matrices are updated. This reduces trainable parameters,
memory use and checkpoint size, enabling repeated DPO and control runs on
small-model families.

\subsection{Direct Preference Optimization}

DPO trains from triples $(x,y_w,y_l)$ containing a prompt, a preferred response
and a rejected response \citep{rafailov2023dpo}. With policy $\pi_\theta$,
reference policy $\pi_{\mathrm{ref}}$ and temperature parameter $\beta$, the
loss is
\begin{equation}
\mathcal{L}_{\mathrm{DPO}}
=-\mathbb{E}\left[
\log \sigma\left(
\beta \log\frac{\pi_\theta(y_w\mid x)}{\pi_{\mathrm{ref}}(y_w\mid x)}
-\beta \log\frac{\pi_\theta(y_l\mid x)}{\pi_{\mathrm{ref}}(y_l\mid x)}
\right)\right].
\end{equation}

The project obtains $(y_w,y_l)$ automatically. If the RAG answer is better,
it is chosen; if retrieval hurts, the no-RAG answer is chosen. In both cases,
the DPO prompt remains retrieval-conditioned. The model is therefore trained
to produce the better response while retrieved documents are present, rather
than being trained to decide whether retrieval should occur.

\subsection{SQuAD, TriviaQA and HotpotQA}

SQuAD v1.1 contains Wikipedia passages, questions and extractive answers
\citep{rajpurkar2016squad}. SQuAD passages are used as one source for synthetic
training data, while official SQuAD validation questions and answer aliases are
used for the frozen 2,000-example primary evaluation. An earlier 500-example
slice is retained only in the supporting SQuAD-only study.

TriviaQA contains trivia questions paired with evidence documents
\citep{joshi2017triviaqa}; HotpotQA contains multi-hop questions and associated
Wikipedia contexts \citep{yang2018hotpotqa}. The final mixed-source experiment
uses evidence text from TriviaQA \texttt{rc}, HotpotQA \texttt{fullwiki} and
SQuAD training contexts. Their human questions, answers and supporting-fact
labels are ignored during preference construction. This distinction is
essential to the claim that the preference supervision is automatically
generated from evidence passages.

\subsection{Exact Match, F1 and Retrieval Hit Rate}

Exact Match assigns one when a normalised prediction exactly matches a
reference answer and zero otherwise. Token-level F1 computes the harmonic mean
of token precision and recall. Normalisation follows the SQuAD evaluation
convention: text is lowercased, the articles \emph{a}, \emph{an} and \emph{the}
are removed, punctuation is stripped and whitespace is collapsed. For multiple
references, the maximum score over references is used. Both metrics lie in
$[0,1]$, with higher values better. They are inexpensive and reproducible but
cannot fully judge semantic equivalence or faithfulness to evidence.

Retrieval hit rate measures whether at least one retrieved passage contains a
normalised answer reference as a token-bounded substring. It is a diagnostic,
not a relevance judgement or answer-quality score. The final evaluation reports
two versions: \emph{raw hit} examines the five passages returned by FAISS,
whereas \emph{visible hit} examines only text surviving prompt construction and
the 384-token prompt limit. Raw top-five hit is 0.8885; visible hit is 0.4875
for Qwen and 0.4920 for Llama. This distinction prevents evidence removed by
truncation from being counted as available to the generator.

\subsection{Question-Group Data Splitting}

Preference records derived from the same question must not appear in both
training and validation. The final Phase~1 split groups normalised queries:
99,986 records are used for training and 11,110 for validation, with zero
normalised-query overlap. A later provenance audit found 78 source-passage
crossings in that historical split. The semantic-audit stage therefore also
groups passage identity and near-duplicate components, yielding a leakage-safe
99,985/11,110 split after excluding one zero-signal record. The main Phase~1
scores remain tied to their frozen historical split; the later split is not
retroactively substituted into those trained adapters.

\FloatBarrier
\section{Methodology}
\label{chap:methodology}

\subsection{Pipeline Overview}

The mixed-data pipeline contains seven stages:

\begin{enumerate}
  \item sample passages from SQuAD, TriviaQA and HotpotQA evidence;
  \item generate one factual question and short synthetic answer per passage;
  \item remove malformed and inconsistent synthetic QA examples;
  \item retrieve the top five passages for each generated question;
  \item generate RAG and no-RAG candidate answers;
  \item compare both candidates with the synthetic answer and construct a
  chosen/rejected preference record;
  \item deduplicate, split by normalised question, train with DPO and evaluate.
\end{enumerate}

The pipeline performs actual retrieval. It does not assume that the source
passage is always returned, and it does not insert an oracle document into the
prompt. This distinction is important because the method requires both
retrieval-helps and retrieval-hurts cases.

\begin{figure}[htbp]
\centering
\includegraphics[width=\textwidth]{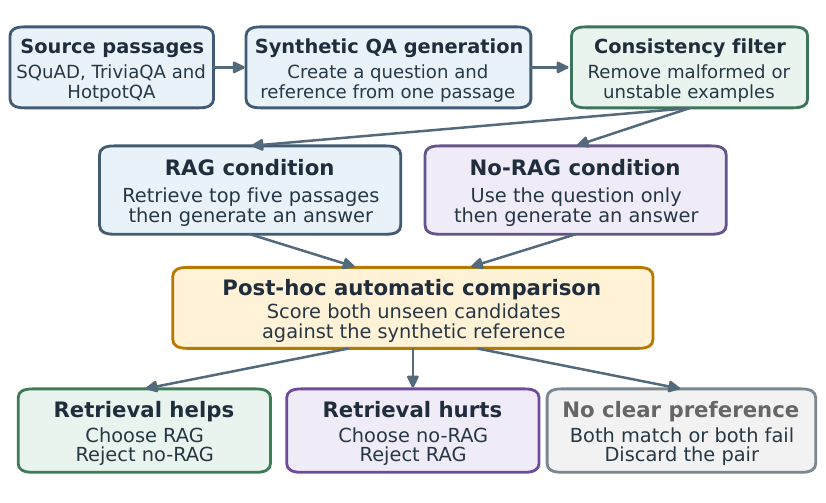}
\caption{Automatic retrieval-outcome preference construction. Both candidate
answers are generated without access to the synthetic reference; it is used
only afterwards to choose a direction or discard the pair.}
\label{fig:method-pipeline}
\end{figure}

Figure~\ref{fig:method-pipeline} shows the preference-construction stage.
It separates the synthetic reference used for post-hoc scoring
from the RAG and no-RAG candidates, neither of which sees that reference while
being generated. The final training object is shown separately in
Figure~\ref{fig:dpo-training-object} beside its training configuration.

\subsection{Passage Sources, QA Synthesis and Data Lineage}

The final mixed-source pool combines two expanded synthesis runs with the
earlier 11,523-pair pool. The 500,000-passage run samples 250,000 TriviaQA
\texttt{rc} evidence passages, 232,000 HotpotQA \texttt{fullwiki} contexts and
18,000 SQuAD training contexts. A second run uses 83,000 further passages whose
hashes are disjoint from the first run. For each passage, Qwen2.5-1.5B is
instructed to generate a question answerable using only that passage and a
concise synthetic answer. The generation seed is 42. Append-only checkpoints
permit recovery without silently regenerating completed records.

The 500,000-passage run yields 471,859 parseable QA records, 225,925 after
round-trip filtering and 86,867 candidate preference pairs. The disjoint
83,000-passage supplement yields 79,211, 37,447 and 14,906 records at the same
three stages. Before cross-run deduplication, these two sources and the earlier
11,523-pair pool contain 113,296 records. Stable-ID deduplication removes 2,200,
leaving 111,096 unique pairs. Table~\ref{tab:pool-lineage} records the exact
contribution of each source after deduplication.

\begin{table}[ht]
\centering
\caption{Lineage of the final Phase~1 preference pool.}
\label{tab:pool-lineage}
\begin{tabular}{lrr}
\toprule
\textbf{Source run} & \textbf{Input pairs} & \textbf{Unique pairs added} \\
\midrule
500,000-passage expanded run & 86,867 & 85,780 \\
83,000-passage supplement & 14,906 & 14,747 \\
Earlier mixed pool & 11,523 & 10,569 \\
\midrule
Final pool & 113,296 & 111,096 \\
\bottomrule
\end{tabular}
\end{table}

No official question, answer or supporting-fact label from TriviaQA, HotpotQA
or SQuAD is used to decide the chosen response during these synthesis runs. The
only preference-construction references are the synthetic answers generated
from evidence passages.

\subsection{Retrieval Corpora and Index Construction}

Every retrieval run uses the exact encoder identified in
Section~\ref{chap:background} (\texttt{all-MiniLM-L6-v2}). Its 384-dimensional
query and document embeddings are $L_2$-normalised and searched with an exact FAISS
\texttt{IndexFlatIP}; inner product therefore equals cosine similarity for the
stored vectors. Retrieval returns the top five passages.

The retrieval collection is the passage set of the current synthesis run, not
a hidden global corpus. The 500,000-passage run indexes those 500,000 passages;
the 83,000-passage supplement builds a separate index over its disjoint
83,000-passage set. The earlier mixed pool was produced by separate SQuAD and
TriviaQA sub-runs, which indexed 10,000 SQuAD training passages and 50,000
TriviaQA evidence passages respectively before merging the resulting pairs.
No joint index is implied by the later merge.

The final downstream evaluation uses a different, fixed closed corpus: all
2,067 unique context paragraphs in the pinned SQuAD v1.1 validation split. The
gold source paragraph is present somewhere in that corpus, but it is never
inserted into the prompt by oracle rule; FAISS must retrieve it. Consequently,
the reported hit rate measures recovery within a closed SQuAD collection and
must not be read as open-domain retrieval performance.

\subsection{Data Provenance and Audit Record}

Every auditable intermediate example retains more information than the final
DPO triple. Table~\ref{tab:audit-schema} separates the origin and role of each
field.

\begin{table}[ht]
\centering
\caption{Provenance of the fields retained for preference-pair audit.}
\label{tab:audit-schema}
\begin{tabularx}{\textwidth}{@{}>{\RaggedRight\arraybackslash}p{0.23\textwidth}Y Y@{}}
\toprule
\textbf{Field} & \textbf{Origin} & \textbf{Role} \\
\midrule
Source passage & SQuAD, TriviaQA or HotpotQA evidence passage & Unlabelled input
for synthetic QA generation. \\
Question & Generated from the source passage & Query used for retrieval and
paired answer generation. \\
Synthetic reference & Generated from the source passage & Automatic reference
for EM/F1 preference construction; not a human gold label. \\
Retrieved passages & all-MiniLM-L6-v2 + FAISS, top-$k=5$ & Actual model input in the RAG
condition. \\
RAG / no-RAG answers & Same base model under two prompt conditions & Candidate
responses compared against the synthetic reference. \\
Scores and signal type & EM/F1 rule and chosen--rejected comparison & Audit,
filtering, margin analysis and control construction. \\
Stable pair ID & Deterministic pipeline metadata & Traceability through
deduplication, merging and splitting. \\
\bottomrule
\end{tabularx}
\end{table}

\subsection{Filtering and Preference Construction}

Malformed generations are removed before scoring. Round-trip consistency
filtering rejects synthetic QA pairs whose regenerated answer is insufficiently
similar to the original synthetic answer. For each retained question, the base
model generates:

\begin{itemize}
  \item a RAG answer from a prompt containing the retrieved passages; and
  \item a no-RAG answer from a question-only prompt.
\end{itemize}

Both answers are scored against the synthetic reference. Let
\begin{equation}
  \operatorname{match}(y,a)=
  \mathbb{1}\!\left[\operatorname{EM}(y,a)=1
  \;\lor\;\operatorname{F1}(y,a)\geq 0.30\right],
\end{equation}
where $a$ is the synthetic reference. A preference pair is retained only when
exactly one candidate matches. The round-trip consistency filter applied at
the preceding stage has its own threshold,
$\max(\operatorname{EM},\operatorname{F1})\geq0.15$. Thus the main
mixed-source experiment uses a binary threshold-crossing rule; it does
\emph{not} require an additional minimum chosen--rejected F1 margin. ``Margin''
elsewhere in the paper denotes the continuous F1 difference used to rank the
separate supporting 1,280-pair SQuAD subset.

The resulting preference rule is:

\begin{center}
\begin{tabularx}{0.94\textwidth}{@{}Y Y Y@{}}
\toprule
\textbf{Condition} & \textbf{Chosen} & \textbf{Rejected} \\
\midrule
RAG matches; no-RAG does not & RAG answer & no-RAG answer \\
No-RAG matches; RAG does not & no-RAG answer & RAG answer \\
Same match state & \multicolumn{2}{l}{Example discarded} \\
\bottomrule
\end{tabularx}
\end{center}

Human gold answers are not used for this preference decision because the
research question concerns supervision that can be generated from unlabelled
passages. Directly fine-tuning on the synthetic reference would also be
possible, but it would test imitation of a generated target rather than the
retrieval-outcome comparison. DPO was selected because each retained example
contains observed contrastive information: one response is promoted and a
specific failure response is suppressed under the same retrieval-conditioned
prompt. The present experiments do not include a matched synthetic-reference
SFT arm, so they do not establish that pairwise training is superior to direct
synthetic-target imitation. Human-answer SFT is reported separately as a
supervised reference point in Section~\ref{chap:results}.

The final pool contains 85,687 retrieval-helps pairs and 25,409
retrieval-hurts pairs. Stable preference-pair identifiers make it possible to
trace merged records back to their source and prevent accidental reassignment
across runs.

\subsection{Shared Prompt and Truncation Policy}

For both signal types, DPO receives the retrieval-conditioned prompt. In a
retrieval-hurts example, the chosen completion is the no-RAG answer, but it is
still learned under a prompt containing retrieved evidence. The objective is
therefore to make the generator robust to retrieved context, including cases
where the evidence is misleading.

Each model's native chat template is applied. When a prompt exceeds the token
budget, only the retrieved-document portion is truncated. The instruction,
question and answer header are retained. This avoids training examples in
which the supervised answer is separated from a damaged or missing question.

\subsubsection{Prompt Templates}

Figure~\ref{fig:prompt-templates} gives the full high-level templates. The
question-only template is used to generate the no-RAG candidate. The RAG
template is used to generate the RAG candidate and later becomes the shared
DPO prompt for both chosen and rejected completions.

\begin{figure}[p]
\centering
\fbox{%
\begin{minipage}{0.92\textwidth}
\small\ttfamily\raggedright
Answer the following question concisely.\par
\medskip
Question: \textless question\textgreater\par
Answer:
\end{minipage}}

\vspace{1.2em}

\fbox{%
\begin{minipage}{0.92\textwidth}
\small\ttfamily\raggedright
Based on the following retrieved documents, answer the question concisely.\par
\medskip
Documents:\par
[Document 1] \textless top-1 retrieved passage\textgreater\par
[Document 2] \textless top-2 retrieved passage\textgreater\par
[Document 3] \textless top-3 retrieved passage\textgreater\par
[Document 4] \textless top-4 retrieved passage\textgreater\par
[Document 5] \textless top-5 retrieved passage\textgreater\par
\medskip
Question: \textless question\textgreater\par
Answer:
\end{minipage}}
\caption{Question-only prompt (top) and retrieval-conditioned RAG prompt
(bottom). Model-specific chat control tokens are added by each model's native
template and are omitted here for readability.}
\label{fig:prompt-templates}
\end{figure}

\subsubsection{Worked Preference-Pair Examples}

Tables~\ref{tab:helps-example} and~\ref{tab:hurts-example} make the constructed
training object concrete. The synthetic reference decides the direction but
is absent from the final DPO record. Both completions are optimised under the
same RAG prompt, including in the retrieval-hurts case.

\begin{table}[htbp]
\centering
\caption{Worked retrieval-helps preference example.}
\label{tab:helps-example}
\small
\begin{tabularx}{\textwidth}{@{}>{\RaggedRight\arraybackslash}p{0.24\textwidth}Y@{}}
\toprule
\textbf{Field} & \textbf{Value} \\
\midrule
Question & What is the name of the main seminary at the University? \\
Retrieved evidence (Doc~2 of 5, excerpt) & ``Its main seminary, Moreau
Seminary, is located on the campus across St.\ Joseph lake from the Main
Building.'' The other four passages do not name the University's main
seminary. \\
Synthetic reference & Moreau Seminary \\
RAG candidate & Moreau Seminary (F1 $=1.000$) \\
No-RAG candidate & The main seminary at the University is named St. John's
Seminary. (F1 $=0.182$) \\
Final DPO record & Prompt: retrieval-conditioned RAG prompt; chosen: RAG
candidate; rejected: no-RAG candidate. \\
\bottomrule
\end{tabularx}
\end{table}

\begin{table}[htbp]
\centering
\caption{Worked retrieval-hurts preference example.}
\label{tab:hurts-example}
\small
\begin{tabularx}{\textwidth}{@{}>{\RaggedRight\arraybackslash}p{0.24\textwidth}Y@{}}
\toprule
\textbf{Field} & \textbf{Value} \\
\midrule
Question & What year did John Punch try to escape? \\
Retrieved evidence (top five, summary) & All five passages describe King John
of England (``Further desertions of John's local allies at the beginning of
1203\ldots''); none mentions John Punch. \\
Synthetic reference & 1640 \\
RAG candidate & The text does not provide information about any specific year
when John Punch tried to escape. (F1 $=0.000$) \\
No-RAG candidate & 1640 (F1 $=1.000$) \\
Final DPO record & Prompt: retrieval-conditioned RAG prompt; chosen: no-RAG
candidate; rejected: RAG candidate. \\
\bottomrule
\end{tabularx}
\end{table}

\subsection{Train/Validation Split}

The 111,096 Phase~1 pairs are grouped by normalised query and split with seed
22 and a validation fraction of 0.1. This produces 99,986 training pairs and
11,110 preference-validation pairs. Normalised-query overlap is zero. A fixed
1,000-record sample of the validation partition is used for stepwise checkpoint
monitoring. A later provenance audit found 78 source passages crossing this
historical split; Section~\ref{chap:audit} therefore uses a stricter grouped
split that also binds passage and near-duplicate components. This distinction
is retained rather than retroactively relabelling the Phase~1 adapters as
leakage-safe under the later rule.

\subsection{DPO Training Configuration}

\begin{figure}[htbp]
\centering
\includegraphics[width=\textwidth]{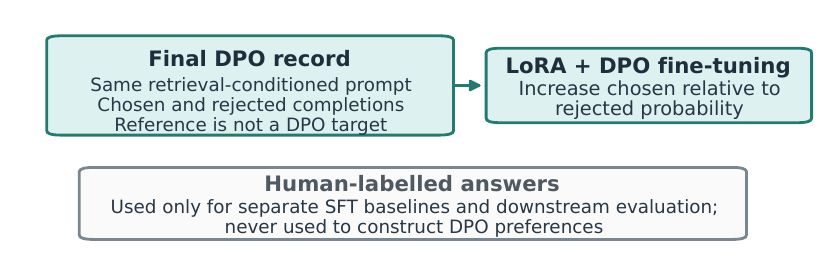}
\caption{The final DPO training object and the boundary around human-labelled
answers. The synthetic reference selects the preference direction but is not a
response target.}
\label{fig:dpo-training-object}
\end{figure}

Figure~\ref{fig:dpo-training-object} isolates what DPO actually receives: the
same retrieval-conditioned prompt paired with chosen and rejected completions.
Human-labelled answers remain outside this path and are used only for separate
supervised baselines and downstream evaluation.

Table~\ref{tab:training-config} lists the reproducibility settings shared by
the mixed-data runs.

\begin{table}[ht]
\centering
\caption{Reproducibility settings for the mixed-data DPO runs.}
\label{tab:training-config}
\begin{tabularx}{0.88\textwidth}{@{}Y Y@{}}
\toprule
\textbf{Setting} & \textbf{Value} \\
\midrule
Training pairs & 99,986 \\
Preference validation / monitor & 11,110 / fixed 1,000 \\
Split unit / seed & normalised query / 22 \\
Learning rate & $1\times10^{-5}$ \\
DPO beta & 0.10 \\
Epochs & 1 \\
LoRA rank / alpha / dropout & 16 / 32 / 0.05 \\
LoRA target modules & \texttt{q\_proj}, \texttt{k\_proj}, \texttt{v\_proj}, \texttt{o\_proj} \\
Micro-batch / gradient accumulation & 1 / 80 \\
Effective batch size & 80 \\
Precision & BF16 \\
Maximum sequence length & 512 \\
Maximum prompt length & 384 \\
Prompt truncation & balanced across retrieved documents \\
Retriever & all-MiniLM-L6-v2, top-$k=5$ \\
Checkpoint / early-stopping patience & 125 steps / 3 evaluations \\
Approximate optimiser updates & 1,250 \\
\bottomrule
\end{tabularx}
\end{table}

An initial attempt to scale the earlier update rate directly to the full pool
used approximately 12,499 optimiser updates and collapsed on the earlier
500-question development slice: Qwen RAG F1 fell from 0.4009 to 0.3059, mean
answer length increased from about 10 to 39 words, and 19.8\% of answers
exceeded 80 words. This failed run was diagnostic rather than a reported
endpoint and motivated explicit update-budget control.

The budget-controlled full-data run therefore reduces the learning rate and
increases gradient accumulation so that one full epoch exposes every training
record but uses about 1,250 optimiser updates. The best checkpoint is selected
using the fixed validation monitor; all final comparisons reload that saved
adapter.

\subsection{Implementation and Compute}

The authoritative Phase~1 suite ran on one NVIDIA GeForce RTX 5080 Laptop GPU
with approximately 16~GB of VRAM. The suite's end-to-end automation took 75
hours and 8 minutes: Qwen main training took 15:04:35, the six Qwen controls took
45:22:19, the Llama comparison took 10:31:21, and evaluation, orchestration and
stage transitions took approximately 4 hours and 9 minutes. The later
label-correction and noise-dose training runs used the same GPU and a further
approximately 20.7 GPU-hours in total.

The retained experiment records include frozen split metadata, configurations,
per-example outputs and SHA-256 manifests so that reported tables can be
reconstructed without relying on mutable working directories.

\subsection{Evaluation Protocol}

Evaluation uses 2,000 SQuAD validation questions sampled with seed 42 from
source indices at or above 2,000 after excluding every gold-context cluster in
the previously inspected first-2,000 pool. The sample contains 1,242 distinct
gold-context clusters. It is a frozen development and quality-gate set, not an
independent hidden test. The pinned SQuAD revision is
\path{7b6d24c440a36b6815f21b70d25016731768db1f}.

The 2,067-paragraph validation corpus, encoder, FAISS index and retrieved
top-five bundles are fixed across base/trained comparisons. Raw hit is computed
on the untruncated top five. Visible hit is recomputed from the documents that
survive the exact effective prompt. EM and F1 use all official answer aliases.
Uncertainty is estimated with 1,000 paired percentile bootstrap resamples over
the 1,242 gold-context clusters, preserving the pairing between base and DPO
predictions and the dependence among questions sharing a paragraph.

The final suite also evaluates random-label, shuffled-document, empty-context,
no-context and helps-only training controls, each capped at 77,124 records and
compared with a size-matched clean control. Section~\ref{chap:results} reports
their numerical results separately from the 99,986-record primary run.

\FloatBarrier
\section{Experiments and Results}
\label{chap:results}

This section contains two complementary studies whose absolute scores should
not be merged. Table~\ref{tab:stage-map} fixes their data, recipe, evaluation
and purpose before any results are presented. The semantic audit is a later stage
reported separately in Section~\ref{chap:audit}.

\begin{table}[!htbp]
\centering
\footnotesize
\setlength{\tabcolsep}{5pt}
\caption{Navigation map for the two experimental studies in this section.}
\label{tab:stage-map}
\begin{tabularx}{\textwidth}{@{}>{\raggedright\arraybackslash}p{0.22\textwidth}Y@{}}
\toprule
\textbf{Stage} & \textbf{Fixed experimental role} \\
\midrule
Primary mixed-source suite &
\textbf{Training pool:} 99,986 of 111,096 unique mixed-source pairs.\newline
\textbf{Recipe:} one cycle, budget-controlled, with a shared split for Qwen and Llama.\newline
\textbf{Evaluation:} frozen 2,000 SQuAD questions after gold-context-cluster exclusion.\newline
\textbf{Purpose:} scale, controls and cross-family replication. \\
\addlinespace
Supporting optimised SQuAD-only study &
\textbf{Training pool:} 1,280 top-margin pairs; quantity sweep from 32 to 2,199;
matched SFT baselines.\newline
\textbf{Recipe:} optimised supporting recipe.\newline
\textbf{Evaluation:} first 500 SQuAD validation questions, a disjoint 500, and
cross-domain checks (TriviaQA, NQ-open).\newline
\textbf{Purpose:} baselines, mechanisms and quality--quantity behaviour. \\
\bottomrule
\end{tabularx}
\end{table}

\subsection{Final Mixed-Source Experiment}

This section contains the primary mixed-source finding. All base-versus-DPO rows use
the same frozen 2,000-question SQuAD evaluation, the same 2,067-paragraph
corpus, all-MiniLM-L6-v2 retriever and exact top-five retrieval bundles.

\subsubsection{Data Scale}

The exact source lineage and deduplication arithmetic are reported once in
Table~\ref{tab:pool-lineage}. The resulting pool contains 85,687
retrieval-helps and 25,409 retrieval-hurts pairs. The historical Phase~1 split
assigns 99,986 pairs to DPO training and 11,110 to preference validation, with
zero normalised-query overlap. The subsequent semantic-audit canonicalisation
excludes one NFKC-equivalent zero-signal record and applies stronger
passage/near-duplicate grouping; that later 111,095-record pool is explained
in Section~\ref{chap:audit}.

\subsubsection{Main Downstream Results}

Table~\ref{tab:current-main-results} reports the primary base-versus-DPO
comparison.

\begin{table}[ht]
\centering
\small
\setlength{\tabcolsep}{3pt}
\caption{Primary top-five RAG results on the shared 2,000-question SQuAD
evaluation. Intervals are paired DPO-minus-base 95\% percentile intervals from
1,000 gold-context-cluster bootstrap resamples (1,242 clusters).}
\label{tab:current-main-results}
\begin{tabular}{llrrl}
\toprule
\textbf{Model} & \textbf{Metric} & \textbf{Base} & \textbf{DPO} &
\textbf{$\Delta$ (95\% CI)} \\
\midrule
Qwen2.5 1.5B & EM & 0.0615 & 0.1555 & +0.0940 [0.0797, 0.1094] \\
Qwen2.5 1.5B & F1 & 0.2347 & 0.3359 & +0.1012 [0.0894, 0.1134] \\
\addlinespace
Llama 3.2 1B & EM & 0.0035 & 0.1030 & +0.0995 [0.0870, 0.1141] \\
Llama 3.2 1B & F1 & 0.1535 & 0.2578 & +0.1043 [0.0939, 0.1155] \\
\bottomrule
\end{tabular}
\end{table}

Both model families show positive paired lexical changes whose cluster
bootstrap intervals exclude zero. The Llama run uses the exact Qwen data split
and training budget, so it supplies limited cross-family replication rather
than a claim of model-family universality. Training is single-seed; the
intervals quantify evaluation-sample uncertainty, not training-seed variance.
At the selected checkpoints, preference accuracy on the fixed monitor is
0.843 for Qwen and 0.830 for Llama. This confirms that both adapters learned
to rank the mined chosen response above the rejected response; it does not
establish that the chosen response is semantically correct.

\subsubsection{Retrieval and Context Diagnostics}

Table~\ref{tab:context-modes} reports the frozen-context diagnostics.

\begin{table}[ht]
\centering
\caption{Final Qwen DPO performance across frozen inference contexts,
evaluated on the primary 2,000-question SQuAD set.}
\label{tab:context-modes}
\begin{tabular}{lrr}
\toprule
\textbf{Context mode} & \textbf{EM} & \textbf{F1} \\
\midrule
Top-five RAG & 0.1555 & 0.3359 \\
Top-three RAG & 0.2095 & 0.4221 \\
Top-one RAG & 0.2485 & 0.4580 \\
No-RAG & 0.0395 & 0.1530 \\
Empty retrieval block & 0.0255 & 0.1336 \\
Shuffled inference context & 0.0290 & 0.1263 \\
Oracle context & 0.3755 & 0.6544 \\
\bottomrule
\end{tabular}
\end{table}

The raw top-five answer-containment hit rate is 0.8885, but Qwen's visible hit
rate after prompt truncation is only 0.4875 (0.4920 for Llama). Top-one and
top-three outperform top-five, while oracle context is much stronger than all
retrieval modes. These results identify retrieval ranking, multi-document noise
and the prompt token budget as bottlenecks. Because the retriever is frozen,
the base/DPO deltas in Table~\ref{tab:current-main-results} reflect changed
generation under identical retrieved bundles; they do not establish faithful
evidence use.

\subsubsection{Final-Suite Training Controls}

Table~\ref{tab:final-controls} reports the size-matched training controls.

\begin{table}[ht]
\centering
\small
\caption{Qwen training controls, each capped at 77,124 records --- the
retrieval-helps count in the training split, and the largest size the
helps-only arm can reach --- and evaluated on the same 2,000 questions. F1
intervals are paired differences from the size-matched clean control.}
\label{tab:final-controls}
\begin{tabular}{lrrl}
\toprule
\textbf{Condition} & \textbf{RAG EM} & \textbf{RAG F1} &
\textbf{$\Delta$F1 vs. clean (95\% CI)} \\
\midrule
Matched clean & 0.1730 & 0.3438 & reference \\
Random labels & 0.0610 & 0.2342 & $-$0.1096 [$-$0.1225, $-$0.0974] \\
Shuffled documents & 0.2930 & 0.4210 & +0.0772 [0.0648, 0.0893] \\
Empty context & 0.2965 & 0.4144 & +0.0706 [0.0585, 0.0809] \\
No context & 0.2125 & 0.3676 & +0.0238 [0.0143, 0.0333] \\
Helps only & 0.2605 & 0.3822 & +0.0384 [0.0272, 0.0499] \\
\bottomrule
\end{tabular}
\end{table}

Randomising chosen/rejected directions returns performance close to the frozen
base, supporting the claim that preference direction carries useful signal.
The higher lexical scores of the shuffled-, empty- and no-context controls are
accompanied by much shorter answers, so they cannot be interpreted as evidence
that irrelevant evidence improves semantic correctness. The helps-only arm
also outperforms matched clean, though its answers likewise shorten markedly
(6.2 versus 10.3 mean words), so the same lexical caveat applies. Dropping
the 22,862 retrieval-hurts records removes about 23\% of the training split,
whereas the repair ablation in Section~\ref{chap:audit} flips a 3.75\% dose;
both results are consistent with the dose--response reading developed there.
The post-hoc check
below and the label audit in Section~\ref{chap:audit} constrain that
interpretation.

\subsubsection{Post-Hoc Semantic and Grounding Check}

An OpenAI \texttt{gpt-5.6-sol} evaluator with medium reasoning compares the
saved Qwen main and base answers on the same 2,000 rows, prompts and visible
evidence. It is outside the preference-construction and training chain.
Correctness and grounding are judged in separate, condition-anonymous requests
with balanced answer-slot permutations, repeat checks and quote verification.
Qualification used deterministic controls and frozen technical gates; the
full run passed its coverage and repeat-reliability checks.
Table~\ref{tab:main-semantic} reports 10,000-resample
gold-context-cluster bootstrap intervals. These are automatic endpoints, not
human factuality labels.

\begin{table}[ht]
\centering
\small
\caption{Automated blind Qwen main-versus-base semantic endpoints. Values are
percentages; intervals are for the paired percentage-point difference.}
\label{tab:main-semantic}
\begin{tabular}{lrrl}
\toprule
\textbf{Endpoint} & \textbf{Main} & \textbf{Base} &
\textbf{Main$-$base (95\% CI)} \\
\midrule
Semantic correctness & 44.85 & 44.25 & +0.60 [$-$0.79, +2.04] \\
Strict grounding & 43.65 & 42.30 & +1.35 [$-$0.25, +2.96] \\
Correct and grounded & 36.83 & 35.32 & +1.51 [+0.35, +2.71] \\
\bottomrule
\end{tabular}
\end{table}

The primary semantic-correctness interval crosses zero, so the frozen
superiority gate is not met. Grounding is non-inferior and the supporting joint
endpoint is positive, but neither result warrants the claim that DPO reliably
improves semantic correctness. The later label audit examines a different
question: whether the automatic preference directions themselves are valid and
whether repairing verified errors changes training.

\subsection{Supporting Optimised SQuAD-Only Study}

These experiments use the supporting SQuAD-only preference pool and an optimised
top-margin recipe. They provide supervised baselines, stronger evaluation,
ablation and error analysis. They must not be merged numerically with the
mixed-data table without noting the different data selection and
experimental purpose. In particular, they use the previously inspected first
500 SQuAD validation questions, whereas the final suite samples 2,000 questions
from later source indices after gold-context-cluster exclusion; the two base
scores are therefore not expected to match.

\subsubsection{Base, DPO and SFT Comparison}

Table~\ref{tab:meeting3-main} compares the optimised DPO model with its
supervised references.

\begin{table}[ht]
\centering
\small
\setlength{\tabcolsep}{3pt}
\caption{Supporting SQuAD-only result table on the first 500 SQuAD validation
questions. DPO uses 1,280 top-margin preference pairs; SFT uses
human-labelled SQuAD answers.}
\label{tab:meeting3-main}
\begin{tabular}{lrrrr}
\toprule
\textbf{Setting} & \textbf{RAG EM} & \textbf{RAG F1} &
\textbf{No-RAG EM} & \textbf{No-RAG F1} \\
\midrule
Base Qwen2.5 1.5B & 0.212 & 0.4009 & 0.008 & 0.0772 \\
DPO, top-margin 1,280 & 0.648 & 0.7192 & 0.064 & 0.1375 \\
SFT, matched 1,280 & 0.658 & 0.6898 & 0.060 & 0.1239 \\
SFT, full 2,199 & 0.656 & 0.6917 & 0.060 & 0.1262 \\
\bottomrule
\end{tabular}
\end{table}

The optimised SQuAD-only DPO model is competitive with the supervised references: matched
SFT has slightly higher RAG EM, while DPO has higher RAG F1. This supports a
cost comparison between synthetic preference training and human-labelled SFT,
but not a claim that DPO universally outperforms SFT. The No-RAG columns
improve only in relative terms and remain very low in absolute value (at best
0.064 EM / 0.1375 F1), so no usable closed-book capability is claimed.

\subsubsection{Disjoint SQuAD Validation Slice}

Table~\ref{tab:meeting3-heldout} repeats the comparison on a disjoint slice.

\begin{table}[ht]
\centering
\caption{Supporting evaluation on SQuAD validation examples 500--999.}
\label{tab:meeting3-heldout}
\begin{tabular}{lrrr}
\toprule
\textbf{Setting} & \textbf{RAG EM} & \textbf{RAG F1} & \textbf{Hit rate} \\
\midrule
Base Qwen2.5 1.5B & 0.178 & 0.3993 & 0.930 \\
DPO, top-margin 1,280 & 0.586 & 0.7009 & 0.930 \\
SFT, matched 1,280 & 0.630 & 0.7074 & 0.930 \\
SFT, full 2,199 & 0.612 & 0.6952 & 0.930 \\
\bottomrule
\end{tabular}
\end{table}

The improvement is not restricted to the first 500 SQuAD validation examples.
However, this is a same-distribution disjoint slice, not a fully independent
benchmark. On this slice, matched SFT is stronger than DPO in EM and slightly
stronger in F1, which limits any general SFT-parity claim.

\subsubsection{Cross-Domain Checks}

Table~\ref{tab:meeting3-crossdomain} reports the cross-domain checks.

\begin{table}[ht]
\centering
\caption{Cross-domain checks for the supporting SQuAD-only DPO model.}
\label{tab:meeting3-crossdomain}
\begin{tabular}{llrrr}
\toprule
\textbf{Dataset} & \textbf{Model} & \textbf{RAG EM} & \textbf{RAG F1} &
\textbf{Hit rate} \\
\midrule
NQ-open & Base & 0.006 & 0.0724 & 0.128 \\
NQ-open & DPO & 0.022 & 0.0598 & 0.128 \\
TriviaQA & Base & 0.230 & 0.4043 & 0.826 \\
TriviaQA & DPO & 0.516 & 0.6106 & 0.826 \\
\bottomrule
\end{tabular}
\end{table}

TriviaQA improves strongly when the retrieval corpus contains suitable
evidence. NQ-open is mixed: EM rises, but F1 falls and retrieval hit rate is
only 0.128. This indicates that transfer depends heavily on retrieval-corpus
fit. These results are supplementary and should not be used to claim robust
open-domain generalisation.

\subsubsection{No-Context DPO Ablation}

Table~\ref{tab:meeting3-nocontext} isolates the role of training-time context.

\begin{table}[ht]
\centering
\small
\setlength{\tabcolsep}{3pt}
\caption{Supporting mechanism ablation. Chosen and rejected responses are held
fixed; only the training-time retrieval context is removed. The base and
retrieval-conditioned rows repeat Table~\ref{tab:meeting3-main} for
reference.}
\label{tab:meeting3-nocontext}
\begin{tabular}{lrrrr}
\toprule
\textbf{Setting} & \textbf{RAG EM} & \textbf{RAG F1} &
\textbf{No-RAG EM} & \textbf{No-RAG F1} \\
\midrule
Base model & 0.212 & 0.4009 & 0.008 & 0.0772 \\
Retrieval-conditioned DPO & 0.648 & 0.7192 & 0.064 & 0.1375 \\
Question-only DPO & 0.566 & 0.6460 & 0.018 & 0.0678 \\
\bottomrule
\end{tabular}
\end{table}

Question-only DPO preserves a large part of the RAG-mode improvement, showing
that answer style and prompt-format alignment contribute substantially. The
retrieval-conditioned model adds 0.082 RAG EM and 0.073 RAG F1 over the
question-only control. This establishes an additional lexical-metric advantage
when retrieval context is present and is consistent with a retrieval-context
contribution, but it does not by itself isolate faithful evidence use from
other context-conditioned changes. The shuffled-document control is the more
direct test of that mechanism.

\subsubsection{Pair-Count Sweep}

\begin{figure}[tbp]
\centering
\includegraphics[width=0.75\textwidth]{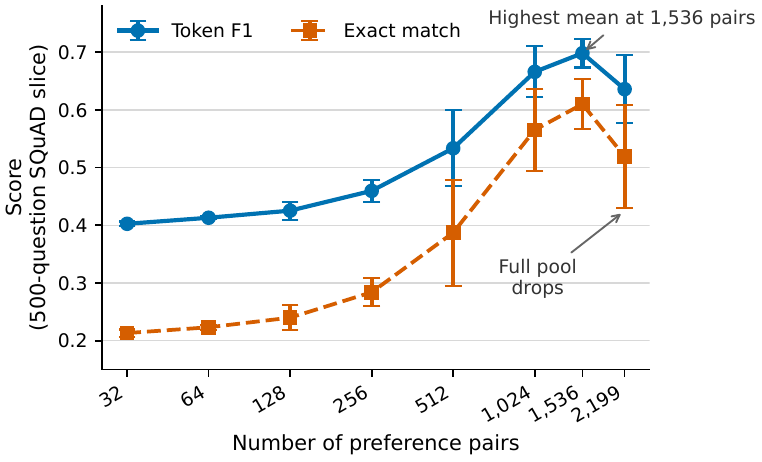}
\caption{Supporting pair-count sweep. Points are means across three seeds and
error bars show one standard deviation. The nested random subsets improve
most strongly between 512 and 1,024 pairs, peak at 1,536, and fall when the
full 2,199-pair pool is used.}
\label{fig:meeting3-paircount}
\end{figure}

Figure~\ref{fig:meeting3-paircount} plots the multi-seed pair-count sweep.

Performance increases most strongly between 512 and 1,024 pairs, and the
full 2,199-pair pool has a lower mean than 1,536 pairs, although the
three-seed spreads of the two arms overlap. The trend is consistent with a
quality--quantity trade-off rather than a monotonic benefit of scale. For each seed, the pair
list was shuffled once with that seed and each dose took a nested prefix of the
same permutation; the three seeds therefore change subset composition. This
random-subset sweep is distinct from the separately optimised 1,280-pair
top-margin model and does not select a favourable subset at each dose.

\subsubsection{Retrieval-Stratified Analysis}

Table~\ref{tab:meeting3-stratified} splits the evaluation by retrieval
outcome.

\begin{table}[ht]
\centering
\caption{Supporting RAG F1 on the first 500 SQuAD validation questions, split
by whether retrieval contains an answer.}
\label{tab:meeting3-stratified}
\begin{tabular}{lrrrr}
\toprule
\textbf{Subset} & \textbf{$n$} & \textbf{Base F1} & \textbf{DPO F1} &
\textbf{$\Delta$} \\
\midrule
Retrieval hit & 463 & 0.4335 & 0.7706 & +0.3371 \\
Retrieval miss & 37 & 0.0985 & 0.0946 & $-$0.0039 \\
\bottomrule
\end{tabular}
\end{table}

The DPO gain is concentrated on examples where the retriever supplies useful
evidence. When retrieval misses, the model does not improve. This supports a
narrow claim about generator behaviour under successful retrieval and rejects
the stronger claim that DPO solves retrieval failure. The stratified rows
come from a separate re-evaluation of the same 500 questions; mild
run-to-run nondeterminism in the retrieval--generation chain makes their
reconstructed aggregate differ slightly from Table~\ref{tab:meeting3-main}
without affecting the direction of the split.

\subsubsection{Manual Audit Examples}

A small qualitative audit covers three characteristic cases. The complete
retrieval-helps and retrieval-hurts training records are shown in
Tables~\ref{tab:helps-example} and~\ref{tab:hurts-example}; the summary below
focuses on their interpretation and on an additional failure case.

\begin{description}[style=nextline]
  \item[Clean retrieval-helps case.] For the question asking for the name of
  the main seminary at the University, the synthetic reference and RAG answer
  are both ``Moreau Seminary'', while no-RAG produces an incorrect seminary.

  \item[Plausible retrieval-hurts case.] For the question about the event that
  began the British military and political presence in New York, no-RAG gives
  the Battle of Long Island while the retrieved context distracts the RAG
  answer toward the Great Fire of New York.

  \item[Metric-sensitive noisy case.] A question about two literary works
  receives two semantically incorrect candidates, but generic token overlap
  allows one to pass the F1 threshold. This demonstrates that automatic labels
  benefit from margin-based prioritisation and semantic audit even though the
  primary mixed-source rule itself has no additional margin cutoff.
\end{description}

\subsubsection{Published SQuAD Reference Points}

Published comparison points provide context but not direct baselines. Official
SQuAD v1.1 leaderboard values such as human performance (82.304 EM / 91.221
F1) and BERT single-model performance (85.083 / 91.835) are useful only as
context. They use the official hidden extractive-QA test setting, whereas the
supporting study uses a 500-example validation subset, a small generative model
and a RAG pipeline. The internal base/DPO/SFT comparison is therefore the valid
controlled comparison.\footnote{Official reference page:
\url{https://rajpurkar.github.io/SQuAD-explorer/}.}

\subsection{Scope of the Control Evidence}

The completed no-context experiment tests whether the training effect can be
explained entirely by exposure to retrieved documents, while the pair-count
sweep, semantic repair experiment and random-flip dose--response study test
different aspects of signal quantity and quality. Together they show that a
large part of the lexical gain is associated with answer style, that relevant
retrieval context adds a further lexical advantage, and that sufficiently
large direction noise damages training.

The mixed-data suite includes numerical shuffled-document, random-label,
empty-context, no-context and helps-only controls. These controls show that
preference direction matters and that much of the lexical gain can survive
without relevant training-time evidence. They still do not isolate faithful
evidence use: the interventions also change prompt content and answer style,
and the suite lacks a matched synthetic-reference SFT arm. The conclusions
therefore remain narrower than a causal claim that the main-run gain is due
specifically to grounding or to the retrieval-hurts portion of the data.

\FloatBarrier
\section{Semantic Label Audit and Noise Robustness}
\label{chap:audit}

The limitations identified in the initial experiments, the metric-sensitive manual
audit case in Section~\ref{chap:results} and the pair-count sweep all point
at the same unexamined risk: the preference directions are derived from token-overlap
scores against synthetic references, and nothing in the pipeline verifies that
they are semantically correct. This section reports an audit stage
that addresses the risk directly. It asks two questions in sequence: first,
\emph{how wrong are the EM/F1-derived preference directions}, and second,
\emph{does correcting them change the trained model}. The answers are, in
short: substantially wrong in one specific stratum, while correcting the
verified subset produces no detectable downstream evaluation difference ---
and both halves of that answer carry information for the main research
question.

\subsection{Audit Sample and Judging Pipeline}

The ``canonical pool'' in this section is a traced and normalised derivative of
the final Phase~1 pool, not an unrelated dataset. Phase~1 merged 86,867 pairs
from the 500,000-passage synthesis, 14,906 from its disjoint supplement and the
earlier 11,523-pair mixed pool. Cross-run deduplication left 111,096 records;
the earlier pool contributes 10,569 of them after deduplication. Phase~2
canonicalisation then excludes one legacy record whose two candidates become
identical after Unicode NFKC and whitespace normalisation, leaving 111,095
non-zero-signal records. Table~\ref{tab:audit-lineage} makes the sequence
explicit.

\begin{table}[ht]
\centering
\caption{Relationship between the early mixed pool, final Phase~1 data and the
Phase~2 audit population.}
\label{tab:audit-lineage}
\begin{tabular}{lr}
\toprule
\textbf{Stage} & \textbf{Records} \\
\midrule
Three Phase~1 inputs before cross-run deduplication & 113,296 \\
Final Phase~1 unique pool & 111,096 \\
After zero-signal canonical exclusion & 111,095 \\
Leakage-safe grouped train partition & 99,985 \\
Eligible after development/control exclusions & 95,191 \\
Deterministic semantic-audit sample & 10,000 \\
\bottomrule
\end{tabular}
\end{table}

The audit operates on 10,000 preference pairs sampled deterministically from
the 95,191 eligible grouped-training records after development and control
exclusions. Each pair retains its original EM/F1-derived direction, its stable
identifier, and the exact
retrieval-conditioned prompt used for DPO training, reconstructed through a
hash-verified prompt-trace chain so that the audited object is byte-identical
to the trained object. The sample contains 7,781 retrieval-helps and 2,219
retrieval-hurts pairs.

Semantic direction labels are produced by two independent LLM judge families
and a local verifier:

\begin{enumerate}
  \item \textbf{Primary judge.} MiniMax-M3 evaluates each pair
  (question, retrieved documents, synthetic reference, both candidate
  answers) and states which candidate is semantically better. Because
  single calls are not perfectly reproducible on ambiguous items, each
judgement aggregates three independent samples by majority vote.
  \item \textbf{Blind auditor.} A frozen Qwen snapshot re-judges every pair
  under a blinded frame that hides which candidate came from which
  condition. A pair is accepted only when auditor and primary judge agree
  on direction and the chosen answer passes strict correctness checks.
  \item \textbf{Local verifier.} A three-member NLI ensemble with
  reference-aware mechanical checks holds a veto over accepted pairs whose
  chosen answer contradicts the reference.
\end{enumerate}

Both judges were qualified before use rather than trusted by reputation:
candidate models were probed for per-request reproducibility, blind-position
consistency and format compliance on frozen snapshots, and several larger or
newer models failed these gates and were rejected. During the production run,
known-hard and known-easy control pairs were injected into the blinded stream;
the run gate required at least 95\% pairwise discrimination between the two
control populations (achieved: 98.8\%). All intermediate artefacts are sealed
with SHA-256 manifests and can be replayed offline.

Human adjudication anchors the machine evidence at two points. First, a
200-pair held-out set --- drawn from the same pool but excluded from every
judging, development and training step --- was adjudicated by the author under
a blind A/B protocol (machine pre-labels were visible; the final call was
human). Second, a targeted check of 30 machine-flagged direction-flip pairs
was performed fully blind, with no pre-labels shown.

\subsection{Finding: Direction Errors Concentrate in the Hurts Stratum}

Table~\ref{tab:audit-flip-rates} shows the central audit result.

\begin{table}[ht]
\centering
\footnotesize
\setlength{\tabcolsep}{4pt}
\caption{Fraction of EM/F1 preference directions contradicted by semantic
judgement, by stratum and evidence source. Decidable = items where the source
reached a clear direction. In the final row all 26 decidable flagged cases
support the flip (26/26).}
\label{tab:audit-flip-rates}
\begin{tabular}{lllrr}
\toprule
\textbf{Evidence source} & \textbf{Data} & \textbf{Stratum} &
\textbf{Decidable} & \textbf{Contradicted} \\
\midrule
Dual LLM judges & audit sample & helps & 5,532 & 0.9\% \\
Dual LLM judges & audit sample & hurts & 577 & \textbf{65.0\%} \\
Blind model pre-label & held-out 200 & helps & 136 & 1.5\% \\
Blind model pre-label & held-out 200 & hurts & 26 & \textbf{61.5\%} \\
Human adjudication & held-out 200 & helps & 137 & 2.2\% \\
Human adjudication & held-out 200 & hurts & 28 & \textbf{60.7\%} \\
Human blind check & 30 flagged flips & hurts & 26 & \textbf{100\%} \\
\bottomrule
\end{tabular}
\end{table}

Across four
measurements that differ in data (audit sample vs.\ held-out), instrument (two
LLM families vs.\ human) and protocol, the same picture emerges:
\emph{retrieval-helps directions are essentially sound (0.9--2.2\% error), while
roughly 60\% of decidable retrieval-hurts directions in these expanded-pool
audit samples are semantically reversed}. This percentage is conditional on
the audit sampling and decidability rules; it is not an estimated error rate
for all 25,409 Phase~1 retrieval-hurts records. Under the dual-judge rule,
decidability is itself asymmetric: 71\% of audited helps pairs reach a clear
direction against 26\% of hurts pairs, so the headline figure describes the
decidable quarter of that stratum. In the
fully blind targeted check, all 26 decidable cases contradicted the EM/F1
label (one-sided binomial $p \approx 1.5\times10^{-8}$ against a 50/50 null).

The error mechanism matches the metric-sensitivity concern raised in the
qualitative audit: on these pairs the no-retrieval answer fabricates an entity or
date that happens to share tokens with the synthetic reference, while the
retrieval-conditioned answer is factually correct but phrased differently.
Token overlap rewards the fabrication and penalises the paraphrase, so EM/F1
concludes that retrieval hurt when it in fact helped. Because the held-out
adjudication was performed with machine pre-labels visible, its independence
is qualified (agreement with pre-labels was 99.4\%, consistent with either
correct pre-labels or anchoring); the fully blind 30-pair check therefore
serves as the uncontaminated human anchor.

\subsection{Repair Ablation: No Detectable Evaluation Difference After Correction}

Given the high conditional contradiction rate in the decidable hurts audit,
the natural expectation is that fixing verified errors might improve training.
Three DPO datasets were constructed from the same
10,000 audited pairs: (a)~the original EM/F1 directions; (b)~the same pairs
with 375 direction flips applied --- the full set of decidable
retrieval-hurts directions that both LLM judge families contradicted in
Table~\ref{tab:audit-flip-rates}, from which the 30-case blind human check
was drawn; and (c)~the 3,185-pair subset that passed the full semantic
acceptance rule. Contradicted helps directions (0.9\% of decidable) were
left unrepaired, keeping the intervention specific to the hurts stratum.
Each was trained under seeds 22 and 23, giving six adapters.

The audit recipe differs in examples per epoch and effective batch size from
the 99,986-record main run, but not arbitrarily: it holds the optimiser-update
budget at approximately 1,250. Table~\ref{tab:audit-recipe-comparison} records
the comparison. Both stages use Qwen2.5-1.5B, LoRA rank/alpha 16/32, dropout
0.05 on \texttt{q\_proj}, \texttt{k\_proj}, \texttt{v\_proj} and
\texttt{o\_proj}, learning rate $10^{-5}$, DPO $\beta=0.1$, BF16, maximum
sequence/prompt lengths 512/384 and micro-batch one. No early stopping is used
for the audit arms so that every arm receives exactly the same exposure.

\begin{table}[ht]
\centering
\caption{Why the audit-stage recipe differs from the primary Phase~1 run.}
\label{tab:audit-recipe-comparison}
\begin{tabular}{lrr}
\toprule
\textbf{Setting} & \textbf{Primary Phase~1} & \textbf{Audit arms} \\
\midrule
Training pairs & 99,986 & 10,000 \\
Epochs & 1 & 2 \\
Effective batch size & 80 & 16 \\
Approximate optimiser updates & 1,250 & 1,250 \\
Learning rate / DPO beta & $10^{-5}$ / 0.1 & $10^{-5}$ / 0.1 \\
LoRA rank / alpha / dropout & 16 / 32 / 0.05 & 16 / 32 / 0.05 \\
Seeds & 22 & 22, 23 \\
Checkpoint selection & validation monitor & fixed exposure \\
\bottomrule
\end{tabular}
\end{table}

The audit therefore supports causal comparisons among its own label arms,
which share an identical recipe. Its absolute scores should not be compared
directly with Table~\ref{tab:current-main-results}, because the training
population and evaluation distribution also differ.

All arms learned their constructed training objective: preference accuracy
reached $\sim$0.88 with growing reward margins. The trained models also changed
86\% of held-out answers relative to the base model, and token F1 on the
held-out 200 rose from 0.412 (base) to 0.471 (original labels). The arms,
however, were statistically indistinguishable under the reported evaluations.
On the held-out 200,
the corrected arm showed no gain over the original arm under either token F1
(paired $\Delta$F1 $-0.025$ and $-0.005$ across seeds, both confidence
intervals crossing zero) or a blind pairwise LLM-judge comparison (decided
win rates 0.375 and 0.457, neither significant); roughly 40\% of hurts-case
generations were byte-identical between arms.

Because the held-out 200 repair test offers only five to seven decidable
hurts comparisons per seed, the null was re-tested at higher power on fresh
data: 1,000 previously unused
retrieval-hurts pairs and 300 retrieval-helps controls were drawn from the
canonical pool with all development, training and audit rows excluded, and
the original and corrected arms were compared by blind pairwise judging on
their generations. This yields 214 and 210 decidable hurts comparisons for
the two seeds --- a 30--40$\times$ power increase --- and the corrected-arm
win rates were 0.444 ($p=0.12$) and 0.514 ($p=0.73$): jointly consistent with
no effect. An attempted replication with a judge family outside the labelling
chain failed for technical reasons (fewer than half of its responses were
parseable) and is recorded as incomplete rather than as evidence.

\subsection{Dose--Response: Bounding the Robustness}

A null repair effect admits two readings: the training is robust to this
noise, or the evaluation cannot see label-direction damage at all. To
distinguish them, direction-flip noise was injected into the original-label
dataset at nested doses of 10\%, 20\%, 40\%, 50\%, 60\%, 80\% and 100\% (the
100\% arm inverts every preference and functions as an
instrument-sensitivity anchor; 50\% is the theoretical zero-net-signal
point), and each dose was trained under the identical recipe with two seeds.

\begin{table}[ht]
\centering
\small
\setlength{\tabcolsep}{3pt}
\caption{Dose--response of DPO under direction-flip label noise. Paired
$\Delta$F1 is measured against the 0\% arm of the same seed on the held-out
200; the LLM-judge column reports the noisy arm's decided win rate against
the 0\% arm (seed 22).}
\label{tab:dose-response}
\begin{tabular}{rrrrrr}
\toprule
\textbf{Noise dose} & \textbf{F1 (s22)} & \textbf{$\Delta$F1 (s22)} &
\textbf{$\Delta$F1 (s23)} & \textbf{Judge win rate} & \textbf{Mean words} \\
\midrule
0\%   & 0.4705 & --- & --- & --- & 13.9 \\
10\%  & 0.4510 & $-0.020^{*}$ & $-0.022^{*}$ & 0.487 & 12.1 \\
20\%  & 0.4405 & $-0.030^{*}$ & $-0.024^{*}$ & 0.593 & 12.6 \\
40\%  & 0.4331 & $-0.037^{*}$ & $-0.036^{*}$ & 0.594 & 16.8 \\
50\%  & 0.4035 & $-0.067^{*}$ & $-0.060^{*}$ & 0.727 & 18.7 \\
60\%  & 0.3621 & $-0.108^{*}$ & $-0.104^{*}$ & 0.685 & 20.9 \\
80\%  & 0.2918 & $-0.179^{*}$ & $-0.177^{*}$ & 0.515 & 28.1 \\
100\% & \textbf{0.1588} & $-0.312^{*}$ & $-0.310^{*}$ &
\textbf{0.254} ($p<10^{-8}$) & 47.4 \\
\bottomrule
\end{tabular}

\vspace{2pt}
{\footnotesize $^{*}$ paired bootstrap 95\% CI excludes zero.}
\end{table}

\begin{figure}[tbp]
\centering
\includegraphics[width=0.96\textwidth]{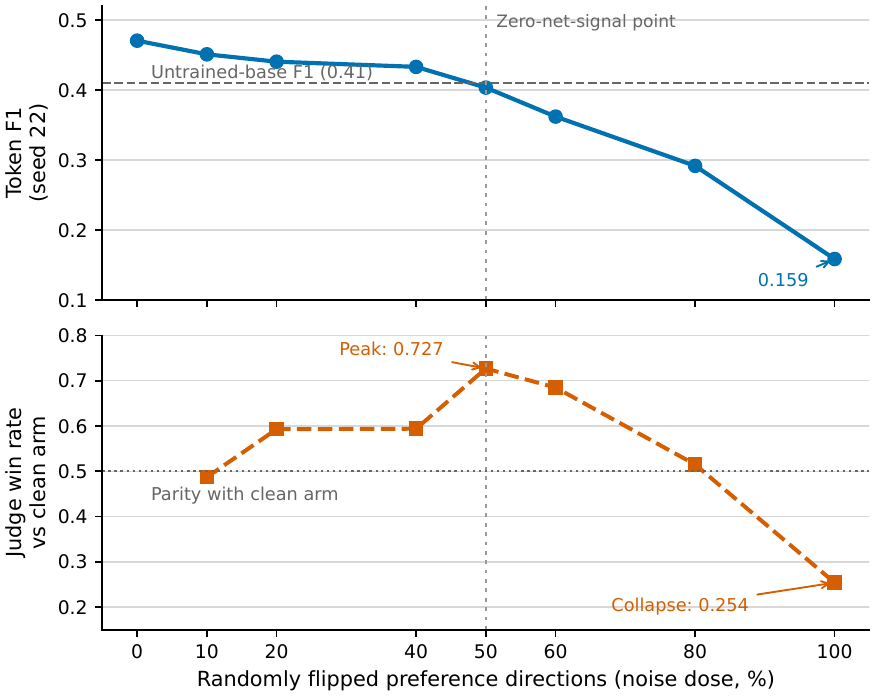}
\caption{Two views of the direction-noise dose--response. Token F1 degrades
monotonically, crossing the untrained-base level near the 50\% zero-net-signal
point. The blind language-model judge instead prefers the intermediate-dose
arms before collapsing under full inversion. Judge rates exclude ties; no
judge comparison is defined for the clean arm against itself.}
\label{fig:dose-response}
\end{figure}

Table~\ref{tab:dose-response} provides the exact values, while
Figure~\ref{fig:dose-response} makes the disagreement between the two
instruments visible. Together they constrain the ambiguity and make the
experiment's additional finding clear. First, the 100\% anchor collapses
catastrophically under both
instruments (F1 0.16, below the untrained base of 0.41; judge win rate 0.25;
mean answer length inflates from 14 to 47 words), so the evaluation chain
demonstrably detects direction damage when it is large. Second, surface F1
degrades monotonically and significantly from the 10\% dose onward. The
sampled curve steepens between 40\% and 50\%, where the expected aggregate
preference direction crosses zero and F1 returns to the untrained-base level
of 0.41, then declines further through the net-inverted regime.

An exploratory
linear interpolation over the low-dose observations puts a 3.75\% random-flip
effect at roughly 0.007 F1, which is inside the measured confidence intervals
of the repair ablation. This extrapolation helps explain why a small effect
might remain undetected, but it is not an equivalence test and the artificial
random flips do not reproduce the structure of the verified label errors.
Both seeds replicate the direction of the F1 curve.

Third --- and unexpectedly --- the LLM judge's curve is \emph{non-monotonic}:
the 50\% and 60\% arms significantly \emph{beat} the clean arm (win rates
0.727 and 0.685), 80\% is at parity, and only 100\% collapses.

A control
probe explains this: judged blind against the clean trained arm, the
\emph{untrained base model itself} wins 62 of 97 decided pairs, against 35 for
the clean arm (win rate 0.639, $p=0.008$). The probe comprises 346 valid
orientation-level calls covering 173 answer pairs; ties are excluded from the
win rate. DPO
training compresses answers (18.8 to 13.9 words) into the concise
reference-matching style that token metrics reward, while the LLM judge
prefers the base model's longer, more detailed answers. Mid-dose arms, whose
training signal is largely cancelled by noise, revert toward base-like
behaviour and inherit that preference; their apparent ``wins'' measure style
reversion, not noise benefit.

The two instruments therefore disagree not
only on the mislabelled pairs but on the value of the training itself
(F1: trained $>$ base; LLM judge: base $>$ trained), with known biases on
both sides (token overlap penalises paraphrase; LLM judges exhibit verbosity
preference). The origin-blinded author adjudication reported below provides an
additional content-focused check, subject to its stated limitations.

\subsection{Interpretation}

The directly quantified explanation for the repair null is scale: the 375
corrected pairs constitute only 3.75\% of the training set, and the exploratory
dose interpolation places an effect of that order within the measured
uncertainty. Conflicting gradients from the much larger unchanged subset and
limited generalisation under low-rank adaptation are plausible additional
mechanisms, but this experiment does not identify their separate causal
contributions.

The practical conclusion for the main research question is
double-edged: the EM/F1 signal contains a localised, systematic labelling
defect, while correcting the high-confidence subset produces no detectable
benefit under the present training and evaluation setup. The dose--response
curve shows that this observation is not unconditional robustness: surface
damage is measurable from a 10\% random-flip dose, the sampled decline steepens
around the 50\% zero-net-signal point, and full inversion is catastrophic
under both automatic instruments.

The mid-dose region
additionally exposes a measurement result in its own right: surface and
LLM-judge instruments disagree there because they reward opposite answer
styles, so claims about training benefit in this regime are
instrument-relative. The content-focused author audit below adds a third
measurement but, given its limited power and protocol constraints, does not
turn either automatic instrument into a semantic gold standard.

\subsection{Origin-Blinded Author Adjudication}

For the author adjudication, forty base-versus-trained answer pairs (drawn from
the 173 held-out cases where the two models differ) were presented with A/B
model origin hidden and no machine pre-labels, with the
explicit instruction that answer length, verbosity and formatting must not be
scored --- only factual content. Twenty-one of 40 were judged tied on content;
the 19 decided cases split 8--11 (trained-arm win rate 0.421, two-sided
$p=0.65$), so a sign test does not reject an even split. This is evidence of no
\emph{detectable} semantic-correctness difference on the audited distribution,
not evidence of equivalence: the exact 95\% interval among decided cases is
wide (approximately $[0.20,0.67]$), and moderate effects in either direction
remain possible.

\subsection{Audit Limitations}

Results are established for one model scale (1.5B) under LoRA and one task
family. The artificial dose study uses nested random flips rather than the
observed structured error process, and the out-of-family judge replication
remains incomplete. In particular, the frozen blind auditor belongs to the
Qwen family, as does the target model, so their agreement is not fully
independent and may contain correlated family-specific errors. The MiniMax
judge, NLI checks and human checks reduce, but do not eliminate, this risk;
all machine semantic judgements retain the general limitations of LLM-based
evaluation.

The author-adjudication protocol has two further limitations. It used one adjudicator (the paper
author), and its Chinese reading aids included interpretive notes about some
candidate errors. It should therefore be treated as an origin-blinded,
annotation-assisted author audit rather than an independent human gold
standard. Taken together with the opposing token-F1 and LLM-judge results, the
audit is consistent with substantial style sensitivity in both automatic
instruments, but it does not establish that style explains their entire
difference. The headline results of Section~\ref{chap:results} use another
evaluation distribution and remain valid as lexical-metric results; their
semantic interpretation is correspondingly limited in
Section~\ref{chap:conclusion}.

\FloatBarrier
\section{Discussion}
\label{chap:discussion}

\subsection{Synthesis of Evidence Across Experimental Stages}

The project contains three complementary empirical stages. First, the primary
mixed-source suite tests whether the signal remains useful when scaled to
111,096 preference pairs. It controls the optimiser-update budget and applies
the same split and recipe across Qwen and Llama. Second, the supporting
optimised SQuAD-only study tests a smaller, high-margin subset. It supplies
SFT, disjoint-slice, cross-domain and pair-count evidence. Third, the semantic
audit tests the reliability of the expanded-pool directions and measures the
effect of correcting or injecting label noise.

No stage should replace the others. The supporting stage provides stronger
peak SQuAD performance and better controlled ablations. The mixed-data stage
provides stronger evidence on data scale, split hygiene and cross-family
transfer. Read together, they support feasibility while also showing that
preference quality, source distribution and model family materially affect the
magnitude of improvement.

\subsection{What the Mixed-Data Result Shows}

The final mixed-source experiment shows positive changes in EM/F1 under a fixed
retriever for both Qwen and Llama. Qwen RAG F1 rises from 0.2347 to 0.3359 and
Llama RAG F1 from 0.1535 to 0.2578; both paired gold-context-cluster bootstrap
intervals exclude zero. This cross-family result reduces the likelihood
that the lexical-metric gain only exploits a Qwen-specific tokeniser or chat
format. It does not by itself establish cross-family transfer in semantic
correctness. The shared split and model-specific chat templates make the
comparison stronger than two independently selected runs.

The Phase~1 validation partition has zero normalised-query overlap, and a fixed
1,000-record monitor controls checkpoint selection. This is stronger than a
random record-level split. It is not fully leakage-safe under the later audit
definition, however: provenance recovery found 78 passage crossings. The
semantic-audit stage therefore uses a stricter passage/near-duplicate grouped
split and does not describe the historical adapters as having that later
property.

\subsection{Why the Mixed-Data Qwen Result Is Lower Than the Supporting Peak}

The final Qwen full-data result (0.1555 EM / 0.3359 F1) is higher than its
matched frozen base (0.0615 / 0.2347) but lower than the earlier optimised
SQuAD-only result (0.648 / 0.7192). This difference should be stated directly.

The two runs answer different questions and use different evaluation samples.
The supporting study selects a high-margin 1,280-pair subset from a SQuAD-only
pool and optimises against a 500-question SQuAD slice. The final suite trains on
99,986 mixed-source pairs and evaluates a different frozen 2,000-question set
whose gold-context clusters exclude the previously inspected first-2,000 pool.
Its base score is consequently also lower. The final large-data recipe was
chosen to prevent the generation collapse seen when the earlier update rate was
scaled naively. These differences prohibit a direct numerical ranking of the
two recipes, but both stages show that scale without quality and update-budget
control is not guaranteed to improve performance.

Within each stage, only comparisons sharing the same evaluation and baseline
are treated as causal evidence. The primary suite strengthens data-scale,
diagnostic-control and cross-family evidence, but it does not isolate why the
supporting top-margin recipe produced higher absolute scores on its easier and
previously tuned evaluation slice.

\subsection{Reconciling the Context Controls}

The two experimental stages give context controls in opposite lexical
directions and should be compared explicitly. In the supporting SQuAD-only
study, retrieval-conditioned DPO exceeds question-only DPO by 0.082 EM and
0.073 F1. In the final suite, however, shuffled-document, empty-context and
no-context training exceed the size-matched clean control by 0.0772, 0.0706
and 0.0238 F1 respectively. This is not a like-for-like reversal: the stages
use different frozen evaluation samples, training recipes, pool compositions
and selection rules, while the controls also produce different answer-length
distributions. The supporting result therefore shows a retrieval-context
advantage for that high-margin SQuAD recipe; the final result shows that the
larger mixed-source gain cannot be attributed solely to relevant
training-time evidence.

Even within the final evaluation, the 77,124-record matched-clean control
scores 0.3438 F1, compared with 0.3359 for the 99,986-record primary run. The
smaller control is selected and composed differently, so this 0.0079 gap does
not prove that fewer pairs cause better performance. It is nevertheless
consistent with the pair-count sweep's warning that scale is non-monotonic
when pair quality and source mix change. Finally, the shuffled-document arm is
a diagnostic rather than a perfectly clean grounding intervention: the donor
passage still contains the recipient answer in 644 of 77,124 records (0.835\%).
That small contamination and the intervention's prompt/style effects further
limit a causal grounding interpretation.

\subsection{Retrieval Grounding Versus Answer Style}

The final controls show that context and output form interact strongly. Random
labels return RAG F1 to 0.2342, close to the frozen base, so chosen/rejected
direction contains useful supervision. Yet shuffled-document, empty-context
and no-context training attain higher lexical scores than the size-matched
clean control while producing much shorter answers. They therefore do not
support the simple interpretation that the clean model learned more faithful
evidence use. The automated blind evaluation finds only a +0.60 percentage
point semantic-correctness estimate for main over base, with 95\% CI
$[-0.79,+2.04]$ percentage points, although its supporting correct-and-grounded
endpoint is positive. The most defensible conclusion is that DPO changes
answer strategy and lexical alignment, while a reliable improvement in primary
semantic correctness is not established.

Retrieval remains a major bottleneck independently of training. Raw top-five
hit is 0.8885, visible hit after prompt construction only 0.4875, top-one and
top-three outperform top-five, and oracle-context F1 is 0.6544. These results
motivate better ranking and evidence packing rather than attributing every
generation change to grounding.

\subsection{Data Quality and Signal Balance}

The pair-count sweep indicated that quality can outweigh quantity. The final
pool contains 25,409 retrieval-hurts cases among 111,096 pairs, compared with
217 of 2,199 in the supporting SQuAD-only pool. This expands coverage of
misleading retrieval but also increases exposure to the stratum where the
semantic audit finds concentrated direction errors.

Manual audit confirms both sides of the signal. Clean retrieval-helps and
plausible retrieval-hurts examples exist, but token-overlap thresholds can
select pairs where both candidates are wrong. Stable IDs, source metadata,
explicit thresholds and held-out preference validation make the process auditable,
but they do not turn EM/F1 into a semantic judge.

\subsection{What the Training Effect Is --- and Is Not}

The audit stage (Section~\ref{chap:audit}) allows the nature of the DPO
improvement to be stated more precisely than a metric delta. In the
origin-blinded author audit that excludes style, the base-versus-trained
comparison finds no detectable semantic-correctness difference on the audited
distribution; its small sample and annotation-assisted single-rater protocol
preclude an equivalence claim. Separately, token metrics and answer length show
that training moves outputs toward a shorter, more reference-matching form
(13.9 vs.\ 18.8 words on average). The LLM judge instead prefers the longer
base answers, and the human audit did not score usability. The established
training effect is therefore output-format and metric alignment rather than
added factual knowledge. Such alignment may be practically useful in a
short-answer system, but usability was not directly measured here. What the
evidence does not support is the stronger reading that the model became more
factually capable.

This reframing also exposes a measurement lesson with scope beyond this
project. The preference labels, the headline evaluation metric and the
training objective all share the token-overlap family, so part of the
measured gain is circular --- the model is optimised toward the instrument
that grades it. The natural remedy, an LLM judge, turns out to carry an
opposite style bias. For pipelines that mine preference data from automatic
metrics --- a currently popular recipe --- the audit section's four
empirical cautions apply: metric-derived direction labels contain systematic,
stratum-concentrated errors rather than uniform noise; correction of the
high-confidence 3.75\% subset produces no detectable evaluation benefit in
this setup, while artificial random-flip damage is measurable from 10\%; gains
measured with the label-generating metric family are partly circular; and
LLM-judge replacements introduce style sensitivities of their own. Resolving
semantic effects requires an adequately powered, independently annotated
human comparison rather than treating either automatic instrument as a gold
standard.

Table~\ref{tab:style-compression-examples} makes the aggregate style change
concrete. The examples are rows 4, 11 and 20 of the sealed 40-pair audit. They
were selected from cases judged content ties under the origin-blinded protocol,
so the display isolates compression rather than presenting the shorter answer
as more correct.

\begin{table}[tbp]
\centering
\footnotesize
\setlength{\tabcolsep}{4pt}
\caption{Real base-versus-trained answer pairs illustrating style compression.
Each pair was judged a content tie in the origin-blinded author audit.}
\label{tab:style-compression-examples}
\begin{tabularx}{\textwidth}{@{}>{\RaggedRight\arraybackslash}p{0.32\textwidth}Yp{0.20\textwidth}@{}}
\toprule
\textbf{Question} & \textbf{Base answer} & \textbf{Trained answer} \\
\midrule
When did Portuguese missionaries arrive in the kingdom of Gelu? & In 1624,
Portuguese missionaries Jesuit Father Ant\'onio de Andrade and Brother Manuel
Marques first reached the kingdom of Gelu in western Tibet. & In 1624. \\
\addlinespace
What city does Hollywood Casino St. Louis operate in? & Hollywood Casino St.
Louis operates in Maryland Heights, Missouri. & Maryland Heights, Missouri \\
\addlinespace
What mountain range separates France and Spain? & The Pyrenees mountain range
separates France and Spain. & Pyrenees \\
\bottomrule
\end{tabularx}
\end{table}

\subsection{Limitations}

\begin{enumerate}
  \item The main downstream result uses a frozen 2,000-example SQuAD
  development/quality-gate evaluation, not an independent hidden test.
  Cross-family validation is not the same as cross-domain generalisation.

  \item Synthetic reference answers and EM/F1-derived preference labels are
  noisy. Preference accuracy measures learned ordering, not factual quality.
  This limitation is now quantified rather than open:
  Section~\ref{chap:audit} shows the noise is concentrated in the
  retrieval-hurts stratum (approximately 60\% reversed among decidable hurts
  cases in the expanded-pool audit samples) and that correcting the verified
  3.75\% subset produces no detectable difference under the reported
  downstream evaluations. This is neither a whole-pool error estimate nor an
  equivalence result.

  \item The retriever is fixed. The method improves the generator when
  retrieval succeeds but does not solve retrieval misses.

  \item Main and control training runs use one seed. Their cluster-bootstrap
  intervals describe evaluation-sample uncertainty, not training-seed
  variance. The controls alter strong aspects of the training input and do not
  isolate every mechanism behind the main-run gain.

  \item The historical Phase~1 query-group split has zero query overlap but 78
  passage crossings identified by the later provenance audit. The stricter
  grouped split is used by the audit stage but was not retroactively used to
  retrain the primary Phase~1 adapters.

  \item The supporting recipe selection used the SQuAD evaluation distribution.
  Its high peak should be interpreted together with the disjoint-slice and
  cross-domain checks rather than as an unbiased final benchmark.
\end{enumerate}

\subsection{Future Work}

Four extensions follow directly from the evidence. First, a matched
synthetic-reference SFT baseline should use the same questions, retrieved
prompts and training budget as DPO. Read alongside the completed
shuffled-document, random-label and helps-only controls, this would distinguish
pairwise retrieval-utility supervision from target imitation, prompt-format
effects and the contribution of the noisy retrieval-hurts stratum.

Second, semantic outcome evaluation requires a larger, independently
annotated and origin-blinded comparison with multiple raters, an explicit
adjudication protocol and confidence intervals narrow enough to test a
predefined practically meaningful effect. This is necessary before claiming
that lexical improvements transfer to factual correctness or faithful evidence
use.

Third, a scale and generalisation study should vary preference quantity,
margin and source composition while adding a new QA domain, a domain-matched
corpus and an alternative retriever. Such a design would separate generator
transfer from retrieval coverage and test whether the result depends on the
MiniLM index, corpus or top-$k$ choice.

Finally, multi-round re-synthesis should be attempted only after the preference
signal has been made semantically reliable. Candidate approaches include
noise-robust preference objectives \citep{chowdhury2024provably}, stricter
acceptance rules and independently validated semantic supervision. The central
question for a recursive extension is not merely whether more pairs improve
EM/F1, but whether each round preserves or improves the validity of the signal
being amplified.

\FloatBarrier
\section{Conclusion}
\label{chap:conclusion}

The completed evidence shows that retrieval usefulness, operationalised by
synthetic-reference EM/F1 differences, can provide an automatic preference
signal that changes small RAG generators and improves their token-overlap
scores. The final pipeline combines expanded TriviaQA, HotpotQA and SQuAD
evidence synthesis with the earlier mixed pool to obtain 111,096 deduplicated
preference pairs without using the sources' human QA labels as preference
supervision. The historical normalised-query split assigns 99,986 pairs to
training and 11,110 to validation with zero query overlap; the later audit
records and repairs its passage-level leakage limitation.

On the frozen 2,000-example SQuAD evaluation, DPO improves Qwen2.5 1.5B RAG
F1 from 0.2347 to 0.3359 (paired difference 0.1012, 95\% CI [0.0894, 0.1134])
and Llama 3.2 1B RAG F1 from 0.1535 to 0.2578 (difference 0.1043, 95\% CI
[0.0939, 0.1155]). The fixed retriever's raw top-five answer-containment hit
rate is 0.8885, but the Qwen-visible hit after prompt truncation is only 0.4875.
The changes are therefore generator changes under fixed retrieval, not
retriever improvements; the raw/visible gap also shows that retrieval and
evidence packing remain substantial bottlenecks.

In the automated blind main-versus-base evaluation, semantic correctness is
44.85\% versus 44.25\%, a +0.60 percentage-point estimate whose 95\% interval
[$-0.79$, +2.04] crosses zero. The supporting correct-and-grounded endpoint is
positive, but the primary semantic superiority gate is not met. The lexical
result is therefore statistically clear while the semantic claim remains
qualified.

The supporting SQuAD-only experiments provide essential context. DPO is
competitive with matched SFT in the optimised SQuAD-only setting; the gain
persists on a disjoint SQuAD slice; TriviaQA transfer is positive when evidence
coverage is strong; and NQ-open is weak when retrieval hit rate is low. In the
final suite, randomising labels removes the lexical gain, whereas shuffled-,
empty- and no-context controls obtain high surface scores partly by producing
much shorter answers. These controls show that preference direction matters
while also preventing EM/F1 from being equated with faithful evidence use. The
pair-count sweep and the budget-controlled full-data run both warn that more
synthetic data or more optimiser updates are not automatically better.

The audit stage (Section~\ref{chap:audit}) adds a second, equally
important layer to this claim. The EM/F1-derived preference directions
contain a real and localised defect: about 60\% of \emph{decidable}
retrieval-hurts cases in the expanded-pool audit samples are semantically
reversed. This conditional pattern is triangulated across two
LLM judge families, held-out data and human checks, although the human evidence
has anchoring, selection and single-rater limitations. Correcting the 375
high-confidence errors produces no detectable advantage over the original
labels under the reported F1 and pairwise-judge evaluations, including a
fresh test with 30--40$\times$ more decidable hurts comparisons. This is not
evidence that the policies are identical. An artificial random-flip study
shows measurable F1 damage from 10\% and catastrophic damage under full
inversion; exploratory low-dose interpolation is consistent with a 3.75\%
effect being too small for the reported evaluation to resolve. The main EM/F1
results therefore remain valid as lexical-metric findings, while the label
error and evaluation uncertainty limit their semantic interpretation.

The audit stage also sharpens what ``answer better'' can mean. On the audited
distribution, an origin-blinded, annotation-assisted author comparison that
excludes style finds no detectable difference in semantic correctness between
the base and trained models. Its 19 decided cases give a wide interval and do
not establish equivalence. The surface metric favours concise,
reference-matching answers, while the LLM judge favours the longer base
answers; this disagreement is consistent with style sensitivity in both
instruments. The defensible reading is therefore that DPO teaches the concise,
reference-aligned answering form rewarded by EM/F1 across both model families,
while a cross-family semantic-correctness improvement is not established by
the present evidence.

This contribution must also be read against closely related work. Synthetic
RAG self-training, RAG/no-RAG comparisons and small-model preference
optimisation have each been demonstrated previously
\citep{mao2024ragstudio,shi2025rpo,finlayson2025selfdemos,liu2025roserag}.
The paper therefore does not claim to introduce any of those broad
ingredients. Its distinct empirical object is the deliberately minimal,
reference-hidden and post-hoc outcome rule: both candidates are generated
before the synthetic reference is used to choose a direction, and the
resulting direction errors are then measured, repaired and stress-tested
rather than assumed to be valid.

\subsection{Answers to the Research Questions}

\begin{enumerate}[label=\textbf{RQ\arabic*:},leftmargin=4.2em]
  \item \textbf{Downstream improvement.} Yes at the lexical level: DPO
  improves held-out RAG EM/F1 over the matched base for both Qwen and Llama.
  The frozen semantic-correctness superiority gate is not met.

  \item \textbf{Signal reliability.} The ordering is learnable and survives
  preference validation, but reliability is uneven. Decidable
  retrieval-hurts directions contain concentrated semantic reversals;
  correcting the verified subset has no detectable downstream effect, while
  controlled random noise causes measurable damage from 10\%.

  \item \textbf{Quantity, source mix and quality.} Performance is
  non-monotonic in pair count. Selection quality, source composition and
  optimiser-update budget matter, so the evidence rejects a simple
  more-data-is-better account.

  \item \textbf{Transfer and retrieval dependence.} The lexical gain
  replicates across Qwen and Llama, but cross-domain performance depends on
  retrieval coverage and corpus fit. Cross-family semantic improvement and
  general open-domain transfer are not established.
\end{enumerate}

The appropriate claim is therefore limited but substantive: automatic
RAG/no-RAG comparisons can train small generators from two model families to
score substantially better under a fixed retrieval setup. The label noise
inherent in those comparisons is measurable, while correcting the verified
subset has no detectable evaluation impact in the present setup. The
improvement is established at the level of surface metrics and
reference-aligned output form; establishing a semantic-correctness gain would
require a larger, independently annotated human evaluation. The project does
not establish general open-domain retrieval performance, faithful evidence use
or monotonic scaling with data volume.

The answer to the research question is therefore a qualified yes. Retrieval
usefulness, when operationalised by synthetic-reference EM/F1 differences, can
serve as an automatic preference signal for fine-tuning small RAG generators
in a setting without human preference annotation: the signal is learnable and
improves held-out lexical QA scores across two model families. This supervision
setting is not presented as a priority claim. The signal is not established as
a sufficient stand-alone proxy for semantic correctness, and its
retrieval-hurts directions require particular caution. The contribution is the
controlled evidence for lexical feasibility together with the empirical
boundary placed on the signal's semantic interpretation.

\FloatBarrier
\section*{Ethics and Research Integrity}

This project uses publicly available question-answering datasets and
open-weight language models. It does not recruit human participants, collect
personal data, or use private user records. No human QA answer or
supporting-fact label from TriviaQA, HotpotQA or SQuAD is used as preference
supervision in the mixed-data experiment. Synthetic questions,
references and model responses are treated as potentially noisy research
artefacts. The analysis reports uncertainty and known measurement limitations,
and no machine-generated judgement is presented as an independent human gold
standard. 

\bibliographystyle{unsrtnat}
\bibliography{references,references_additions}
\end{document}